\documentclass{article}
\usepackage[utf8]{inputenc}

\usepackage{amsmath,amsfonts}
\usepackage[caption=false,font=footnotesize,labelfont=sf,textfont=sf]{subfig}
\usepackage{textcomp}
\usepackage{adjustbox}
\usepackage{pdfpages}

\usepackage[top=3.5cm, bottom=3.5cm, left=2.5cm, right=2.5cm]{geometry}

\usepackage{pgfplots}
\DeclareUnicodeCharacter{2212}{−}
\usepgfplotslibrary{groupplots,dateplot}
\usetikzlibrary{patterns,shapes.arrows}
\pgfplotsset{compat=newest}
\usepackage{tikz}
\usetikzlibrary{shapes,positioning,fit,calc}
\usepackage{circuitikz}
\usetikzlibrary{decorations}
\usetikzlibrary{decorations.pathmorphing}
\usetikzlibrary{decorations.pathreplacing}
\usetikzlibrary{decorations.shapes}
\usetikzlibrary{decorations.text}
\usetikzlibrary{decorations.markings}
\usetikzlibrary{decorations.fractals}
\usetikzlibrary{decorations.footprints}
\usetikzlibrary{babel}
\tikzset{>=latex}
\usetikzlibrary{arrows,automata}
\usetikzlibrary{math}

\usepackage{color,soul}
\usepackage{url}

\title{Tortuosity scaling in graphite electrodes predicted by a combined FEM and EIS workflow
}
\author{Pierrick Guichard, François Cadiou, Christophe Bourcier, Benoit Mathieu, Eric Woillez}
\date{June 2026}

\begin{document}

\maketitle

\section*{Keywords}

Digital twin, Particle database, Granular mechanics, Ionic diffusion, Electrode compression, Bruggeman model.

\section*{Abstract}



Understanding the evolution of tortuosity in graphite anodes under applied pressure is critical for optimizing ionic transport properties of lithium-ion batteries. While traditional approaches, such as the Discrete Element Method (DEM), rely on simplified particle shapes (e.g., spheres or ellipsoids), they fail to accurately capture the complex morphology (intricate surface irregularities and lamellar structure) of real graphite particles. A novel Finite Element Method (FEM) workflow modeling the mechanical compression reveals that surface roughness dominates tortuosity, with real graphite particles exhibiting values up to 50\% higher than smooth morphological approximations. This explains why Bruggeman’s model is not valid for real graphite particles, as the inverse dependence $\tau \propto \frac{1}{\phi}$ of tortuosity $\tau$ to porosity $\phi$ is assessed and confirmed by EIS measurements on the same graphite electrodes.
Consequently, tortuosity might be underestimated in industrial models, potentially leading to overestimated battery performance in fast charge/discharge regimes.

\section{Introduction}

The electrochemical performance of lithium-ion batteries at high charge and discharge rates is particularly dependent on ionic transport properties \cite{jiang2016elucidating} \cite{arora2000comparison}. Indeed, the increased current density requires $\text{Li}^+$ ions to move rapidly through the electrode, which is a granular assembly of active material (graphite and silicon at the anode). More precisely, the ions move through the porous gaps between the active particles, which are filled with electrolyte. Porosity $\phi$ is a key parameter that characterizes the transport properties of the microstructure \cite{chen2022porous}. This parameter quantifies the macroscopic porous volume available to the ions for diffusion. Tortuosity $\tau$ is a second parameter that characterizes the ability of ions to move through the porous volume \cite{thorat2009quantifying} \cite{ebner2014tortuosity}. It is highly dependent on the shape of the gaps between active material particles and the length of the diffusion pathways \cite{ghanbarian2013tortuosity}. Thus, tortuosity introduces a second, microscopic layer of description for the electrode, complementing the macroscopic layer provided by porosity. It is therefore a key parameter in the Doyle-Fuller-Newman model \cite{reddy2019accelerating}, which is used to predict battery performance. High tortuosity is particularly detrimental to battery performance because it limits ion mobility and, consequently, the available current at high charge or discharge rates \cite{chen2020tortuosity}.

For graphite anodes, tortuosity is typically assessed using one of the two following methods. Electrochemical Impedance Spectroscopy (EIS) is a direct experimental method for measuring the electrode's resistance to ionic transport \cite{chang2010electrochemical} \cite{lazanas2023electrochemical}. It is based on measuring the electrode's impedance at different sinusoidal voltages with given frequencies. The contribution of the ionic transport to the impedance is then isolated to estimate tortuosity. Alternatively, tortuosity can be estimated numerically using X-ray tomography \cite{chen2014tortuosity} \cite{shanti2014x}. This approach involves scanning the electrode and then reconstructing the 3D shape and position of every constituent in the microstructure. An ionic diffusion simulation is then performed, yielding a semi-numerical estimate of tortuosity.

Battery manufacturing requires a precisely controlled process \cite{liu2021current}, with steps that significantly impact diffusion properties such as tortuosity. First, the active material is mixed with additives to create a slurry, which is then applied to the current collector - a thin layer of copper or aluminum. The slurry is then dried before being calendared at pressures of up to hundreds of megapascals. While the coating and drying steps may slightly influence particle orientation - and thus tortuosity - we believe that the calendaring step is the most critical. This step requires fine-tuning of the applied pressure to simultaneously achieve a high-density electrode with reduced porosity while avoiding an excessive increase in tortuosity due to particle compaction. During cycling, pressure is also known to have a key impact on battery performance \cite{wang2026interplay} \cite{LEONARD2023108422}, mandating a study of diffusion properties under electrode compression.

On the numerical side, the Discrete Element Method (DEM) is one of the most widely used methods for simulating the mechanics of granular electrodes, particularly under compression \cite{gimenez2019numerical} \cite{sonzogni2024discrete}. In DEM, active material particles are modeled as spheres, with their displacement governed throughout the simulation by the applied load, contact force definitions, and Newton's second law. This enables cost-effective modeling of very large particle assemblies (up to hundreds of thousands of particles) with prescribed Particle Size Distributions (PSD), as well as the efficient exploration of a wide range of mechanical parameters, such as friction coefficient, cohesive contacts, mechanical properties of the active material, and particle orientation. However, DEM cannot provide a realistic estimate of tortuosity for graphite particles for the following reasons. First, in DEM, contact is often modeled using the soft-sphere approach, where particles are rigid spheres that can slightly overlap to simulate deformation and contact forces. Additionally, these methods can only account for very simple shapes, such as spheres or ellipsoids, neglecting the lamellar structure of graphite particles. For these two reasons, DEM is expected to fail to properly model the shape of the porous gaps at the microscopic level and is therefore unable to predict accurate tortuosity values, which are highly dependent on this shape.

In this work, we propose to overcome this limitation by applying a Finite Element Method (FEM), which has already proven successful for modelling the calendaring of NMC cathodes \cite{guichard2026finite} to calculate the diffusion properties of graphite anodes under compression. Shapes of real graphite particles, acquired by X-ray nanotomography, are meshed and collected in a database of individual particles. This approach distinguishes itself from more traditional works \cite{usseglio2025microstructure}, which are usually based on the direct meshing of the complete microstructure. 
These particles are then inserted into a workflow for the mechanical simulation of compression. The same procedure is applied to simpler particle shapes (spheres and ellipsoids) to compare the results with those of DEM-like approaches. Simpler shapes are also valuable for isolating the main physical effects driving the compression process. Tortuosity is then determined by an ionic diffusion simulation in the porous volume of the electrode and the physics of the different compression regimes are discussed. Finally, a comparison with results from EIS measurements on electrodes containing the same graphite is performed to assess the numerical workflow's ability to handle real-world electrodes. The observed differences are then discussed before concluding.

\section{From individual particle database to microstructural simulations}

\begin{figure}[ht!]
    \centering
         \subfloat{\begin{adjustbox}{clip,trim=0.cm 0.cm 0cm 0cm,max width=1\linewidth}\includegraphics{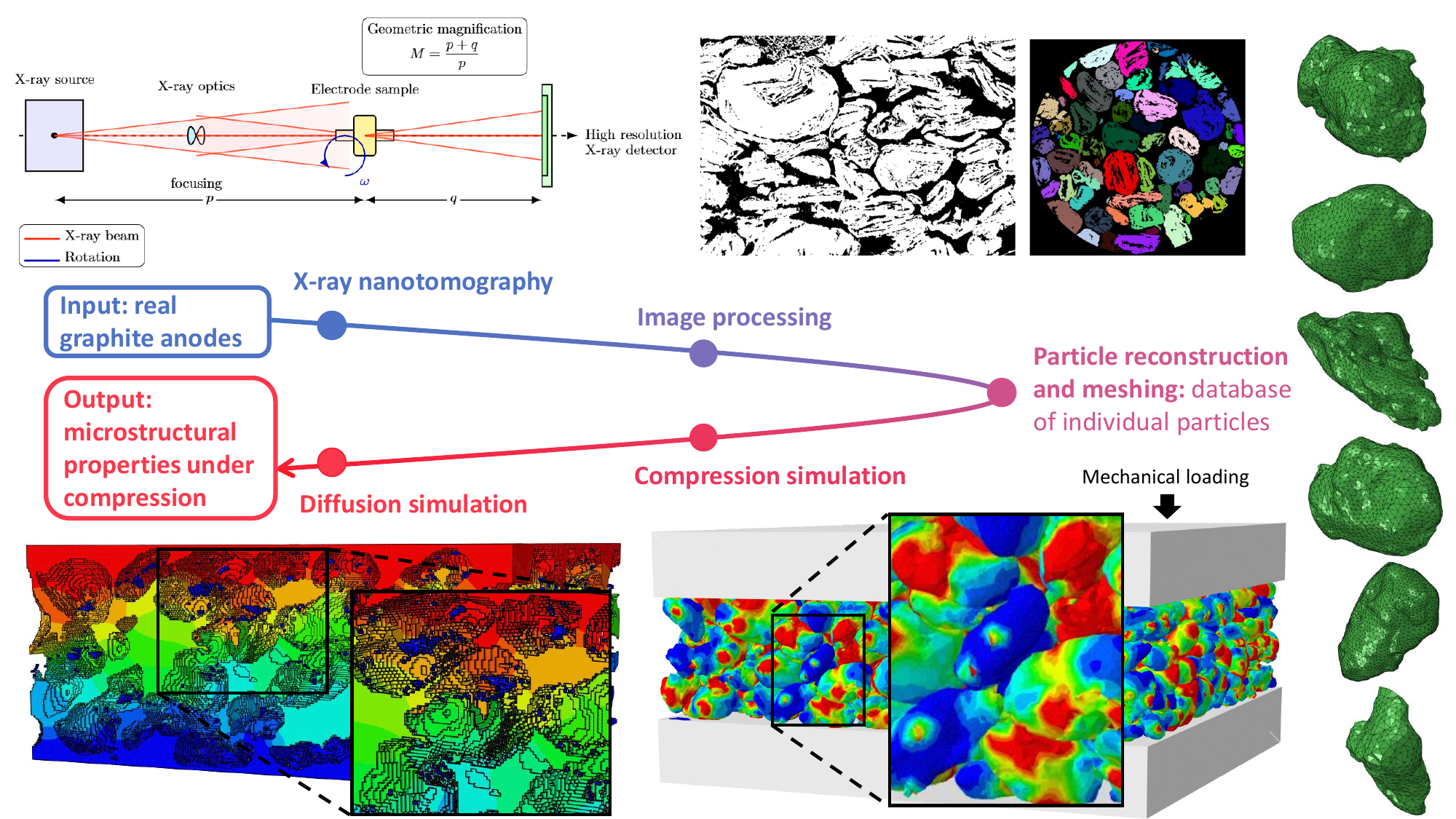}
\end{adjustbox}}
\caption{\textbf{Numerical worfklow} for the simulation of real graphite particles. Images of the electrode sample are rendered by X-ray nanotomography. Individual particles are then segmented by image processing techniques. A database of volumic meshes of individual particles is thus constructed. This allows the generation of arbitrary large microstructures, that are then compressed and postprocessed. }
\label{workflow}
\end{figure}

This study is based on a workflow involving the creation of a database containing the volumic mesh of approximately 100 graphite particles acquired through X-ray nanotomography, image processing and meshing techniques. This database of individual particles is subsequently used for microstructural generation, simulation, and analysis. The complete workflow including the generation of the individual particle database and the microstructural simulations is presented in fig. \ref{workflow}.
The microstructural level is specifically detailled in fig. \ref{numerical_twin} and involves three steps: sedimentation, compression, and diffusion, which serve as digital twins of the manufacturing, calendaring, and EIS measurement processes for electrodes. Practical aspects of the workflow are provided in appendix \ref{section:appendix}. 

\paragraph{X-ray nanotomography and image processing:}

X-ray nano-holotomography performed at the European Synchrotron Radiation Facility (ESRF) on ID16b for a previous work \cite{vanpeene20254doperando} enables the use of high-resolution images of graphite-based electrodes as a basis for this study.
This technique combines absorption and phase-contrast information during reconstruction to provide images in which low-attenuating phases, such as graphite, are clearly visible and contrasting, allowing for precise phase segmentation.
Building on the advanced image processing and labelling methodology described in \cite{vanpeene20254doperando}, all the complete graphite particles are individually extracted from the datasets to create a database of 3D images of single graphite particles to use as a resource in the digital twin.


\paragraph{Individual particle reconstruction and meshing:}

\begin{figure}[ht!]
    \centering
    \subfloat[Particle size and ellipticity distribution. The size is the radius $R$ of a sphere of the same volume than the particle. The ellipticity is the ratio of the maximum to the minimum of the moments of inertia $\frac{\max_{i=1,2, 3} \vert I_i\vert}{\min_{i=1,2, 3} \vert I_i\vert}$.]{\begin{adjustbox}{clip,trim=0.cm 0.cm 0cm 0cm,max width=0.38\linewidth}
\begin{tikzpicture}
\definecolor{sienna1408675}{RGB}{245,215,69}
\definecolor{darksteelblue3111918025512714}{RGB}{167,45,95}
\definecolor{forestgreen4416044}{RGB}{75,12,107}
\definecolor{mediumpurple148103189}{RGB}{0,0,3}
\definecolor{steelblue31119180}{RGB}{238,108,34}

\definecolor{darkgray176}{RGB}{176,176,176}
\definecolor{darkgray130}{RGB}{50,50,50}
\definecolor{crimson2143940}{RGB}{238,108,34}
\definecolor{darksteelblue3111918025512714}{RGB}{167,45,95}
\definecolor{lightgray204}{RGB}{204,204,204}

\begin{axis}[
name=ax1,
tick align=outside,
tick pos=left,
unbounded coords=jump,
x grid style={darkgray176},
xlabel={Value of the geometrical parameter.},
xmin=1.,
xmax=10,
xtick style={color=black},
y grid style={darkgray176},
ylabel={Particle density.},
ymin=0, ymax= 0.4,
ytick style={color=black},
ymajorgrids,
xmajorgrids,
legend style={fill opacity=0.9, draw opacity=1, text opacity=1, draw=lightgray204, at={(0.99, 0.99), font=\footnotesize}},
]






\addplot [semithick, steelblue31119180, line width=1.5pt, smooth]
table {%
1.803695473420491 0.015151515151515152
2.3619537143280986 0.007575757575757576
2.9202119552357066 0.0
3.478470196143314 0.015151515151515152
4.036728437050922 0.08333333333333333
4.594986677958529 0.19696969696969696
5.153244918866138 0.15151515151515152
5.711503159773745 0.16666666666666666
6.269761400681352 0.13636363636363635
6.82801964158896 0.08333333333333333
7.386277882496568 0.07575757575757576
7.944536123404175 0.045454545454545456
8.502794364311782 0.0
9.061052605219391 0.007575757575757576
9.619310846127 0.015151515151515152
};

\addplot [semithick, black, line width=1.5pt, smooth]
table {%
1.3163285970805452 0.045454545454545456
1.5116967599205575 0.15151515151515152
1.7070649227605696 0.1590909090909091
1.902433085600582 0.17424242424242425
2.0978012484405943 0.13636363636363635
2.2931694112806067 0.11363636363636363
2.4885375741206186 0.05303030303030303
2.6839057369606314 0.05303030303030303
2.8792738998006433 0.022727272727272728
3.074642062640656 0.022727272727272728
3.270010225480668 0.030303030303030304
3.4653783883206803 0.022727272727272728
3.6607465511606927 0.0
3.8561147140007046 0.0
4.051482876840717 0.0
4.246851039680729 0.007575757575757576
4.442219202520741 0.0
4.637587365360755 0.0
4.832955528200767 0.0
5.028323691040779 0.007575757575757576
};

\addlegendentry{Particle equivalent radius $R$ (µm).}
\addlegendentry{Particle ellipticity $\frac{\max_{i=1,2, 3} \vert I_i\vert}{\min_{i=1,2, 3} \vert I_i\vert}$}

\pgfmathsetmacro{\meanrad}{5.62};
\pgfmathsetmacro{\stddevrad}{1.36};

\pgfmathsetmacro{\yBase}{0.2}       
\pgfmathsetmacro{\yOffset}{0.08}    
\pgfmathsetmacro{\barHeight}{0.02} 

\draw[steelblue31119180, ultra thick] (axis cs:\meanrad,\yBase) -- (axis cs:\meanrad,\yBase+\yOffset);
\node[above, steelblue31119180, font=\small] at (axis cs:\meanrad,\yBase+\yOffset) {$\mu = \pgfmathprintnumber{\meanrad}$};

\draw[steelblue31119180, thick] (axis cs:\meanrad-\stddevrad,\yBase+\barHeight) -- (axis cs:\meanrad+\stddevrad,\yBase+\barHeight);
\draw[steelblue31119180, thick] (axis cs:\meanrad-\stddevrad,\yBase) -- (axis cs:\meanrad-\stddevrad,\yBase+\barHeight);
\draw[steelblue31119180, thick] (axis cs:\meanrad+\stddevrad,\yBase) -- (axis cs:\meanrad+\stddevrad,\yBase+\barHeight);
\node[above, steelblue31119180, font=\small] at (axis cs:\meanrad,\yBase+\barHeight) {$\pm\sigma = \pgfmathprintnumber{\stddevrad}$};

\pgfmathsetmacro{\meanradd}{2.10};
\pgfmathsetmacro{\stddevradd}{0.60};

\pgfmathsetmacro{\yBased}{0.17}       
\pgfmathsetmacro{\yOffsetd}{0.08}    
\pgfmathsetmacro{\barHeightd}{0.02} 

\draw[black, ultra thick] (axis cs:\meanradd,\yBased) -- (axis cs:\meanradd,\yBased+\yOffsetd);
\node[above, black, font=\small] at (axis cs:\meanradd,\yBased+\yOffsetd) {$\mu =2.10$};

\draw[black, thick] (axis cs:\meanradd-\stddevradd,\yBased+\barHeightd) -- (axis cs:\meanradd+\stddevradd,\yBased+\barHeightd);
\draw[black, thick] (axis cs:\meanradd-\stddevradd,\yBased) -- (axis cs:\meanradd-\stddevradd,\yBased+\barHeightd);
\draw[black, thick] (axis cs:\meanradd+\stddevradd,\yBased) -- (axis cs:\meanradd+\stddevradd,\yBased+\barHeightd);
\node[above, black, font=\small] at (axis cs:\meanradd,\yBased+\barHeightd) {$\pm\sigma =0.60$};

\end{axis}

\end{tikzpicture}
\end{adjustbox}\label{exp_graphite}}\quad
         \subfloat[Volumic mesh of individual graphite particles, with increasing Poisson reconstruction coefficient $\mathrm{PRC}$ (coefficients in the software Salomé: 3, 4 and 6). For the highest accuracy, even internal porosities are rendered by the meshing procedure.]{\begin{adjustbox}{clip,trim=0.cm 0.cm 0cm 0cm,max width=0.59\linewidth}\includegraphics{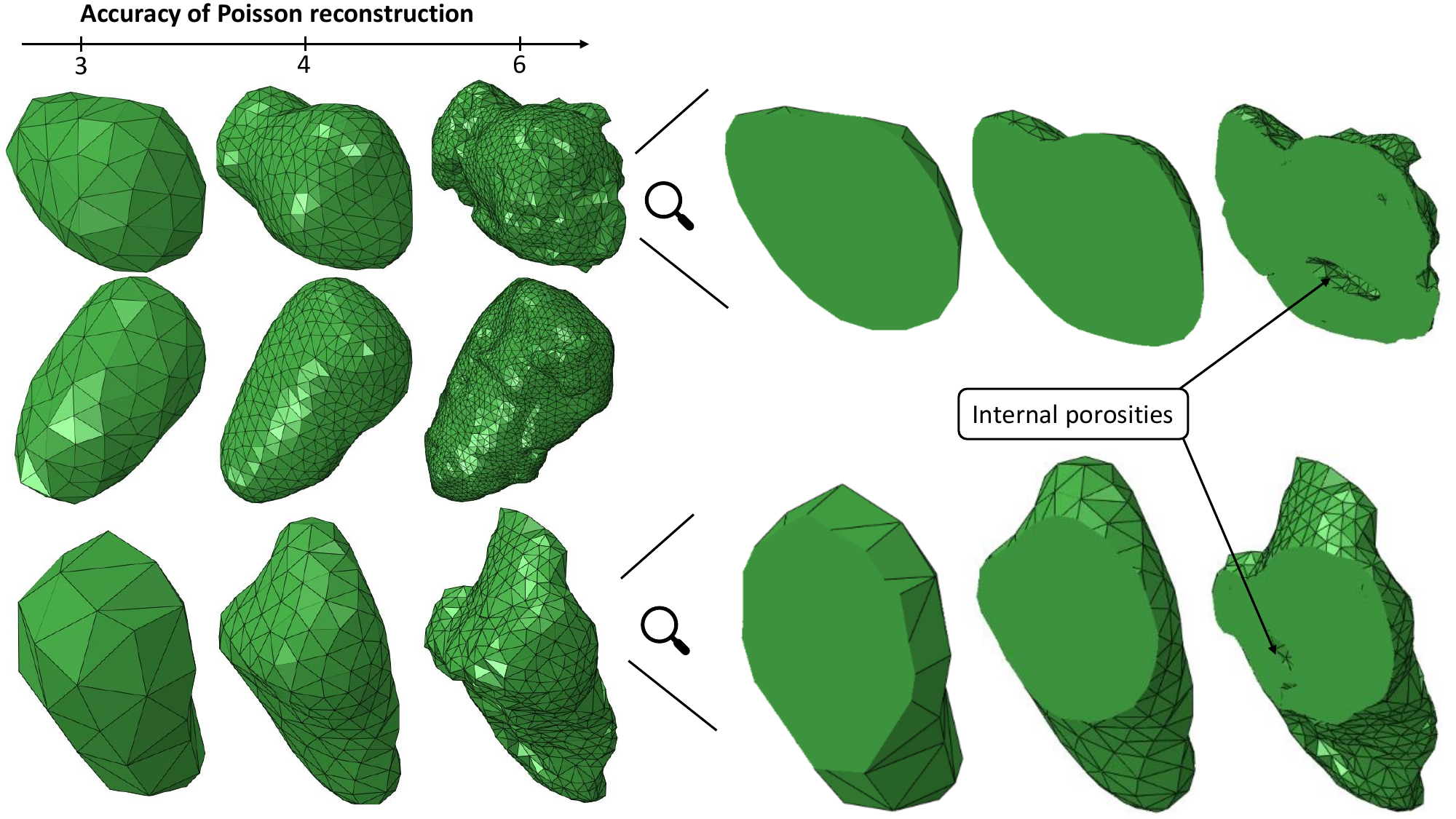}
\end{adjustbox}\label{poisson_reconstruction}}
\caption{\textbf{Database of individual real graphite particles:} particle size distribution (left panel) and volumic mesh (right panel).}
\label{part_database}
\end{figure}

The images produced by the processing have a high level of precision that cannot be retained in their full resolution (for reasons of computational affordability mainly). Also, the shape of each individual voxel must be smoothed. A Poisson reconstruction \cite{kazhdan2006poisson} of the mesh, performed in the software Salomé, achieves both objectives. One parameter of the software (the Poisson Reconstruction Coefficient, denoted $\mathrm{PRC}$) controls the accuracy of the reconstruction and is set in this paper to three different values (3, 4, and 6). As the accuracy increases, the irregular shape of the particles of the database (presented in fig. \ref{part_database}) becomes increasingly recognizable until even internal porosities can be identified (see fig. \ref{poisson_reconstruction}). These porosities are characteristic of the lamellar structure of graphite particles.


 To investigate the effect of ellipticity on the diffusion properties, real graphite particles are replaced by spheres and ellipsoids which act as first-order morphological approximations of the real particles. The approximations are generated such that they have the same volume (for spheres and ellipsoids) and the same ellipticity - based on the ratios of the inertia moments - (for ellipsoids only) than the original particles. The distribution of the radius $R$ of the equivalent spheres and of the ratios of inertia moments $\frac{\max_{i=1,2, 3} \vert I_i\vert}{\min_{i=1,2, 3} \vert I_i\vert}$ of the equivalent ellipsoids are plotted in fig. \ref{exp_graphite}. $I_1$, $I_2$ and $I_3$ are the inertia moments, which are the eigenvalues of the inertia tensor $I$ defined as

\begin{equation}
    I := \begin{bmatrix}
    \int (y^2 + z^2)\; \mathrm{d}m & -\int xy \; \mathrm{d}m & -\int xz \; \mathrm{d}m\\
     -\int xy\;  \mathrm{d}m &  \int (x^2 + z^2)\; \mathrm{d}m & -\int yz\;  \mathrm{d}m\\
     -\int xz \; \mathrm{d}m & -\int yz\;  \mathrm{d}m &  \int (x^2 + y^2)\; \mathrm{d}m
    \end{bmatrix},
\end{equation}
where $\mathrm{d}m$ is the infinitesimal mass located at the coordinate $x, y, z$ of the particle.

\paragraph{Sedimentation:}
This simulation step models the coating of the current collector with the slurry of $600$ active material particles. Numerically, the particles of the database are first randomly distributed in a 3D volume, the lower part of which is bounded by a plate representing the current collector. Once the particles are distributed in the volume, a gravity load is applied to cause them to fall onto the current collector. Material damping (an option in the software that mimics particles moving through a viscous medium) is applied to reduce the particles kinetic energy and to prevent them from bouncing.

\paragraph{Compression:} This step models the application of a uniaxial pressure to the sample.  
The compressing device consists of two plates (each of dimension $160~\text{µm}\times 160~\text{µm}$) and a lateral mold that maintains the particles together. The bottom plate, which mimics the current collector, remains fixed during the compression while the upper compression plate is gradually lowered using a ramp profile to press the particles onto the bottom plate. 
The process is force-controlled rather than displacement-controlled to ensure that the pressure remains within the range of typical values. Specifically, because fracture is not considered here, the applied pressure is limited to $120~\text{MPa}$, which has been observed in \cite{https://doi.org/10.1002/batt.202300371} as the threshold at which fracturing becomes significant in the anode.

An elasto-plastic model with a Young's modulus $E := 15 ~\text{GPa}$ and a Poisson ratio $\nu := 0.25$ is used for the graphite particles, based on experimental data for graphite under uniaxial compression at room temperature \cite{centofante2021high}.

A hard contact model is used to simulate the normal behaviour of graphite particles in interaction. When particles are in contact, a contact pressure is automatically applied by the software to prevent interpenetration of their respective elements. However, small interpenetrations may occur locally due to numerical tolerances.
Coulomb friction is used to model the tangential behaviour of graphite particles in interaction, with a friction coefficient $\mu = 0.3$. This means that the contact is sticky as long as $\vert T\vert \leq \mu \vert N\vert$, with $N$ and $T$ the normal and tangential contact force, and slippy otherwise.

\paragraph{Diffusion:} This step corresponds to the measurement of tortuosity in the porous phase of the compressed sample. To limit potential boundary effects from the external mold, the sample is cropped by $40~\text{µm}$ (more than two particle diameters) in every in-plane direction, reducing its in-plane dimensions from $160~\text{µm}\times160~\text{µm}$ to $80~\text{µm}\times 80~\text{µm}$. The results are checked to assess their correct spatial averaging over the cropped sample. 

Measurement points are uniformly distributed over the compression time. For every selected time, a diffusion simulation is run in the porous part to compute its tortuosity $\tau$, as 

 \begin{equation}\tau :=- D\phi\frac{c_\mathrm{top} - c_\mathrm{bot}}{LJ},
 \label{tortuosite}
 \end{equation} 
where $D$ is the diffusion coefficient of the porous phase, $c_\mathrm{top}$ and $c_{\mathrm{bot}}$ are the applied electric potential, $\phi$ is the porosity, $L$ is the length of the sample and $J$ is the electric flux.

The main difficulty related to solving the diffusion equation is the meshing of the porous phase (defined as the complement of the graphite particles in the volume of the bounding box). This is difficult because the mesh generated from the compression step may have small intersections near the contacts between particles. Traditional meshing softwares do not successfully address this issue. In the best case, only some particles of graphite are successfully extruded, but not all, which compromises the robustness and reliability of the workflow. As an alternative, an Eulerian approach is used here. The complete volume is covered with a regular grid of cubic cells (the Eulerian mesh). The nature of every cell (graphite or void) is assessed based on whether its center intersects any element of a graphite particle or not. The Eulerian elements containing graphite are eventually removed (extrusion) leaving a Eulerian mesh of the porous phase.

\section{Results and discussion}

The workflow described in the previous section is now applied to the graphite particles of the database to evaluate the evolution of tortuosity during the mechanical compression of the anode. Two techniques are used to correlate the observed results with the particle shape properties. First, the impact of first-order shape modifications is analyzed through simulations performed on the first-order morphological approximations (spheres and ellipsoids). Then, the level of Poisson reconstruction accuracy is varied ($\mathrm{PRC} = 3$: smooth surface, $\mathrm{PRC} = 4$: intermediate surface, and $\mathrm{PRC} =  6$: rough surface) to analyze the impact of high-order shape modifications (surface roughness) on diffusion properties.

\subsection{First-order morphological approximations: effect of particle ellipticity and force chain mechanics}

\begin{figure}[ht!]
    \centering
    \subfloat[Effect of force chains and ellipticity on diffusion paths, for the assembly of 600 spheres and real particles ($\mathrm{PRC} = 3$), in the in-plane and transverse direction.]{\begin{adjustbox}{clip,trim=0.cm 7.cm 0cm 0.1cm,max width=1\linewidth}\includegraphics{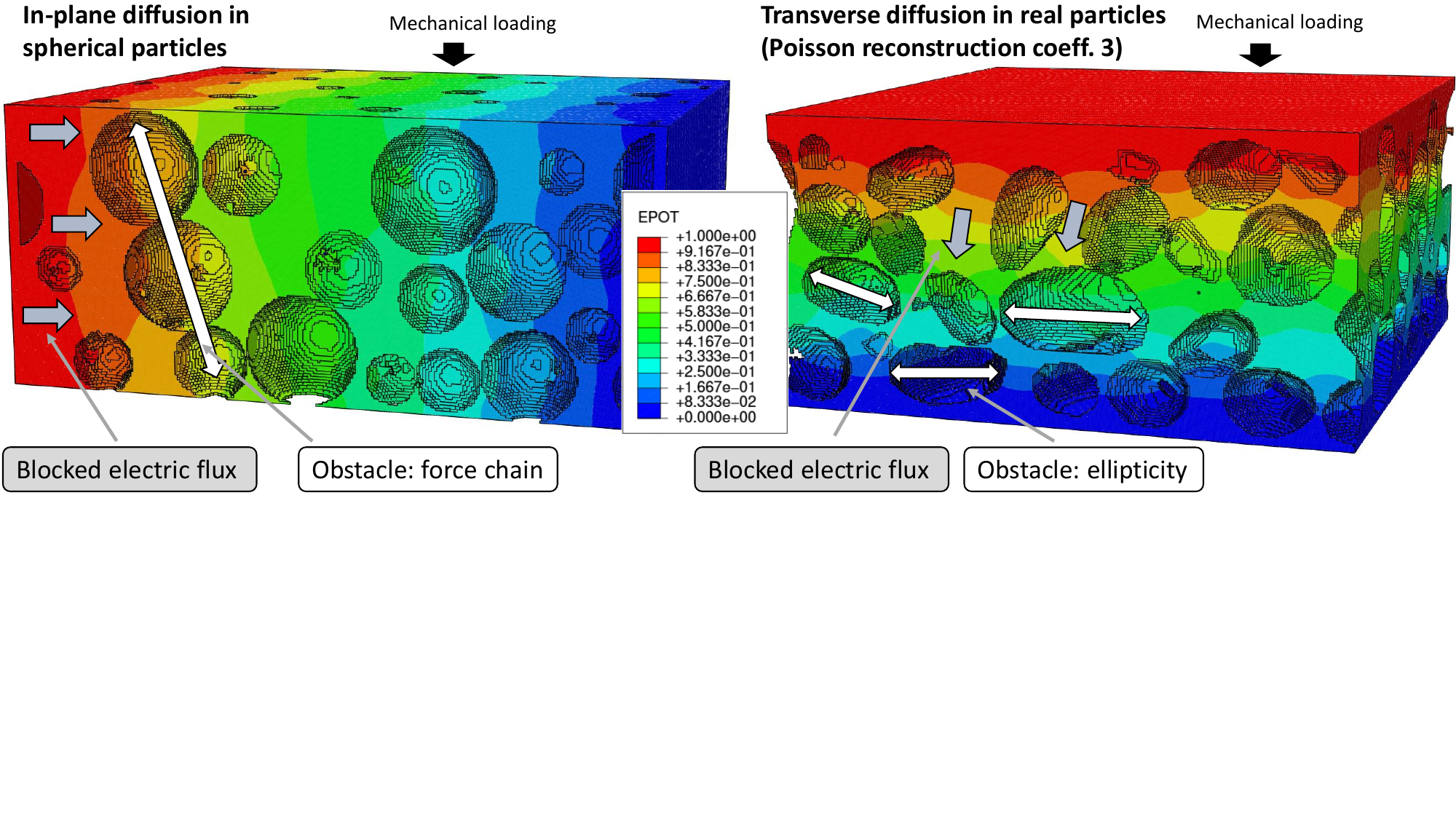}
\end{adjustbox}\label{toy_tortuosity_1}}\\
 \subfloat[Results of the tortuosity in function of porosity, for the toy models. Force chains have a dominant effect on spheres while ellipticity plays the major role for ellipsoids.]{\begin{adjustbox}{clip,trim=0.cm 0.cm 0cm 0cm,max width=0.45\linewidth}\begin{tikzpicture}
\definecolor{sienna1408675}{RGB}{245,215,69}
\definecolor{darkorange25512714}{RGB}{167,45,95}
\definecolor{forestgreen4416044}{RGB}{75,12,107}
\definecolor{mediumpurple148103189}{RGB}{0,0,3}
\definecolor{steelblue31119180}{RGB}{238,108,34}

\definecolor{darkgray176}{RGB}{176,176,176}
\definecolor{darkgray130}{RGB}{50,50,50}
\definecolor{crimson2143940}{RGB}{238,108,34}
\definecolor{darkorange25512714}{RGB}{167,45,95}
\definecolor{lightgray204}{RGB}{204,204,204}

\begin{axis}[
name=ax1,
tick align=outside,
tick pos=left,
unbounded coords=jump,
x grid style={darkgray176},
xlabel={Porosity $\phi$.},
xmin=0.16,
xmax=0.59,
xtick style={color=black},
y grid style={darkgray176},
ylabel={Tortuosity $\tau$.},
ymin=1.05, ymax= 2.42,
ytick style={color=black},
ymajorgrids,
xmajorgrids,
legend style={fill opacity=0.9, draw opacity=1, text opacity=1, draw=lightgray204, at={(0.99, 0.99), font=\footnotesize}},
]

\fill[red!10,  fill opacity=0.8] (axis cs:0,0.44) rectangle (axis cs:0.44,5);

\fill[blue!10,  fill opacity=0.8] (axis cs:0.44,0) rectangle (axis cs:2,5);

\node[
    text=red,
    font=\bfseries\footnotesize,
    text opacity=1,
    draw=white, 
    line width=1.5pt, 
    inner sep=2pt, 
    fill=white, 
    fill opacity=1, 
    rounded corners=2pt 
] at (axis cs:0.365, 1.9) {High pressure};

\node[
    text=blue,
    font=\bfseries\footnotesize,
    text opacity=1,
    draw=white, 
    line width=1.5pt, 
    inner sep=2pt, 
    fill=white, 
    fill opacity=1, 
    rounded corners=2pt 
] at (axis cs:0.515, 1.9) {Low pressure};

\draw[<->, black, line width=2pt] (axis cs:0.2,1.25) -- (axis cs:0.53,1.25);
\node[black, font=\bfseries\footnotesize, anchor=south] at (axis cs:0.35,1.25) {$\tau_{x} < \tau_z$};

\draw[<->, steelblue31119180, line width=2pt] (axis cs:0.37,1.1) -- (axis cs:0.53,1.1);
\node[steelblue31119180, font=\bfseries\footnotesize, anchor=south] at (axis cs:0.45,1.1) {$\tau_{x} < \tau_z$};

\draw[<->, steelblue31119180, line width=2pt, dashed] (axis cs:0.2,1.1) -- (axis cs:0.37,1.1);
\node[steelblue31119180, font=\bfseries\footnotesize, anchor=south] at (axis cs:0.29,1.1) {$\tau_{x} > \tau_z$};

\addplot [semithick, steelblue31119180, line width=1.5pt, dashed]
table {%
0.5284087382608309 1.2811781214797793
0.4473910040216692 1.396885757177994
0.43037151693669257 1.4367418041027646
0.40267494155946154 1.4955733508385916
0.37037182614143266 1.583361331289976
0.3347851314083557 1.6892315020215551
0.2973213869725693 1.7991710008561794
0.26575446274027364 1.92514738109914
0.23373758558358995 2.0569656125424824
0.2065917138600568 2.1897991586066206
0.18159618255828341 2.3132316995158377
};

\addplot [semithick, steelblue31119180, line width=1.5pt]
table {%
0.5256942382864588 1.5775365731668665
0.5031448635788153 1.5462765421076194
0.48181966542297366 1.4706521265764063
0.4618266396098662 1.4618314107156876
0.45371773886478883 1.4583467176123681
0.44848044403833476 1.4577912385501535
0.42822705561767493 1.4709004585675314
0.40519290077623676 1.5151927679705472
0.3701907746074769 1.5719656459781126
0.33572188587681395 1.6498973652470974
0.299520798528129 1.727725743125519
0.26593163082667226 1.8193303429917134
0.23539249394741066 1.9460900623294077
0.20941791873367008 2.0957624955336724
0.1857964472618433 2.235072641942385
};

\addplot [semithick, black, line width=1.5pt, dashed]
table {%
0.5492292499953654 1.2418344755639064
0.42999068144676084 1.4075317662818734
0.41325646955776585 1.4465143902260125
0.3933180710634753 1.498136193725401
0.36455795660016377 1.5741783854136764
0.3281939743619848 1.6696919755836948
0.2946139914443037 1.7712330701763899
0.2641654323774409 1.8727478507975646
0.23728654645368488 1.9830006647912761
0.21116720764591543 2.0962312954225557
0.18684687498095223 2.208208516784049
};

\addplot [semithick, black, line width=1.5pt]
table {%
0.5484952692268755 1.6143745076824711
0.4720376562542556 1.5373367978909054
0.44895011682119773 1.5218184519861089
0.44182277774851886 1.5199382232103475
0.43544840148678876 1.5162245910939427
0.4318396866540606 1.527093650285076
0.41564298813087247 1.5536700187484356
0.39641129738562386 1.5987352431931037
0.3646871653956298 1.6594072277142697
0.3294761023939159 1.7395529139484163
0.29702748941985785 1.8374558267666805
0.26778933407220396 1.9537122179513726
0.23909523174018427 2.0672021000583225
0.21422542980165896 2.203284248237891
0.19135286109982255 2.3366337928024743
};



\addlegendentry{In-plane, spheres.} 
\addlegendentry{Transverse, spheres.} 
\addlegendentry{In-plane, ellipsoids.} 
\addlegendentry{Transverse, ellipsoids.} 

\addlegendentry{In-plane, real part. (3)}
\addlegendentry{Transverse, real part. (3).}

\end{axis}

\end{tikzpicture}
\end{adjustbox}\label{toy_tortuosity_2}}\quad \subfloat[Results of the tortuosity in function of porosity, for the real particules ($\mathrm{PRC} = 3$). Ellipticity is the key driver of the results, as they are comparable to toy models based on ellipsoids.]{\begin{adjustbox}{clip,trim=0.cm 0.cm 0cm 0cm,max width=0.45\linewidth}\begin{tikzpicture}
\definecolor{sienna1408675}{RGB}{245,215,69}
\definecolor{darkorange25512714}{RGB}{167,45,95}
\definecolor{forestgreen4416044}{RGB}{75,12,107}
\definecolor{mediumpurple148103189}{RGB}{0,0,3}
\definecolor{steelblue31119180}{RGB}{238,108,34}

\definecolor{darkgray176}{RGB}{176,176,176}
\definecolor{darkgray130}{RGB}{50,50,50}
\definecolor{crimson2143940}{RGB}{238,108,34}
\definecolor{darkorange25512714}{RGB}{167,45,95}
\definecolor{lightgray204}{RGB}{204,204,204}

\begin{axis}[
name=ax1,
tick align=outside,
tick pos=left,
unbounded coords=jump,
x grid style={darkgray176},
xlabel={Porosity $\phi$.},
xmin=0.2,
xmax=0.53,
xtick style={color=black},
y grid style={darkgray176},
ylabel={Tortuosity $\tau$.},
ymin=1.1, ymax= 2.42,
ytick style={color=black},
ymajorgrids,
xmajorgrids,
legend style={fill opacity=0.9, draw opacity=1, text opacity=1, draw=lightgray204, at={(0.99, 0.99), font=\footnotesize}},
]

\fill[red!10,  fill opacity=0.8] (axis cs:0,0.43) rectangle (axis cs:0.43,5);

\fill[blue!10,  fill opacity=0.8] (axis cs:0.43,0) rectangle (axis cs:2,5);

\node[
    text=red,
    font=\bfseries\footnotesize,
    text opacity=1,
    draw=white, 
    line width=1.5pt, 
    inner sep=2pt, 
    fill=white, 
    fill opacity=1, 
    rounded corners=2pt 
] at (axis cs:0.35, 2) {High pressure};

\node[
    text=blue,
    font=\bfseries\footnotesize,
    text opacity=1,
    draw=white, 
    line width=1.5pt, 
    inner sep=2pt, 
    fill=white, 
    fill opacity=1, 
    rounded corners=2pt 
] at (axis cs:0.475, 2) {Low pressure};

\draw[<->, black, line width=2pt] (axis cs:0.22,1.2) -- (axis cs:0.51,1.2);
\node[black, font=\bfseries\footnotesize, anchor=south] at (axis cs:0.35,1.2) {$\tau_{x} < \tau_z$};

\addplot [semithick, black, line width=1.5pt, dashed]
table {%
0.5145776302820956 1.260889448596321
0.4105439906290546 1.4248983687485506
0.4022927738099134 1.4521679765994302
0.38600332307274177 1.48457902757527
0.3658104752932971 1.541410460431568
0.3400864262061095 1.6119908524073032
0.31280088696675096 1.6842044951341988
0.28842447306767954 1.7567101087305015
0.26750178954316384 1.8221391516957572
0.2427498748621116 1.8869954447933488
0.22235033903641024 1.9500567836318383
};

\addplot [semithick, black, line width=1.5pt]
table {%
0.51366107436139 1.703400237015978
0.45184809095217215 1.6049477280709032
0.42531251302001966 1.592065861396594
0.41772017327283595 1.6136328519894314
0.41443165921314057 1.6192382053823844
0.4141422173039187 1.6316702354561259
0.4029084799413112 1.6353941900583508
0.3870507756501634 1.6517004963881132
0.3674254753769398 1.705771994144582
0.33902420858144555 1.7506784604610355
0.3154929867064581 1.8420392462928494
0.2887634773333431 1.9153418097576616
0.26825860049959727 2.0207108418205726
0.24439596174965522 2.1218768088628237
0.22466455334750426 2.2318562293140465
};

\addlegendentry{In-plane, real part. ($\mathrm{PRC} = 3$).}
\addlegendentry{Transverse, real part. ($\mathrm{PRC} = 3$).}

\end{axis}

\end{tikzpicture}
\end{adjustbox}\label{toy_tortuosity_3}}

\caption{\textbf{Tortuosity in the first-order morphological approximations} consisting in 600 spheres and ellipsoids, compared to the results with the lowest Poisson reconstruction coefficient ($\mathrm{PRC} = 3$). The bottom panels show the evolution of tortuosity during compression, for spheres, ellipsoids and real particles, in the in-plane and transverse direction. The upper panel gives an illustration of the diffusion pathways in cross sections of the sample for all the different cases plotted in the bottom panels. The color scale corresponds to the value of the electric potential.} 
\label{toy_tortuosity}
\end{figure}

The results for the first-order morphological approximations (spheres and ellipsoids) are presented in fig. \ref{toy_tortuosity}, along with the results for real graphite particles with a low Poisson reconstruction coefficient ($\mathrm{PRC} = 3$). Since these particles exhibit significant smoothness, they differ from the first-order morphological approximations through volume-preserving (for spheres and ellipsoids) and inertia-preserving (for ellipsoids) shape transformations that involve very little higher-order modifications. This is essential for isolating the effects of first-order shape modifications on the diffusion properties.

The upper panels of fig. \ref{toy_tortuosity} (fig. \ref{toy_tortuosity_1}) illustrate the diffusion blocking phenomena on cross-sections of the sample, for both spheres (left panel) and real particles (right panel), in both the in-plane and transverse direction. The two bottom panels (fig. \ref{toy_tortuosity_2} and fig. \ref{toy_tortuosity_3}) show the quantitative results of the tortuosity $\tau$ as a function of the porosity $\phi$ during compression for all the types of particles. The bottom left panel presents the results for the spheres (orange curves) and ellipsoids (black curves), while the bottom right panel is dedicated to the real graphite particles with $\mathrm{PRC} = 3$. On the two bottom panels, the solid curves represent the transverse tortuosity while the dashed curves show the in-plane tortuosity.

\paragraph{Morphology-independent properties:} A comparison of the curves shown in the bottom panels indicates that, overall, first-order shape transformations do not significantly impact either the qualitative or the quantitative results of the tortuosity during the compression. Indeed, the black curves of both bottom panels and the orange curve of the bottom left panel exhibit very little difference. The largest relative variation between the curves is of the order of $\frac{\Delta \tau}{\tau} \simeq 5\%$, over the range of porosities investigated in the three simulations. 

All the curves of the two bottom plots can be divided into two different compression regimes: a high pressure ($\geq 5~\text{MPa}$) and a low pressure regime ($\leq 5~\text{MPa}$). In the high pressure regime (porosity $\phi \geq 0.42$), the in-plane and the transverse tortuosity share the same variation direction (both increase as porosity decreases), whereas for low pressure stages their variations are opposite, with the transverse tortuosity even showing an unexpected decrease during compression. This is due to the irregular upper surface of the particle assembly at the very beginning of the simulation. At this stage, the compression plate is often in contact with only a few particles emerging from the particle bed. As these particles are pushed downward into the other particles, they induce an upward movement of the surrounding particles. This locally decompacts the particle assembly, reducing the local porosity. More gaps are created between the particles, which improves ionic flux conduction and leads to a reduction in tortuosity. This effect is not observable in the in-plane direction because the voids existing near the upper surface of the particle bed already allow a large flux to pass in this direction at the beginning of the compression.


\paragraph{Effect of first-order morphological features:} The subtle differences between the three particle populations are particularly useful for identifying the physical phenomena that govern the diffusion properties in the sample.
During the electrode compression, there is a competition between two different effects, as presented in the upper panels of fig. \ref{toy_tortuosity}. On the one hand elliptical particles (ellipsoids or real graphite particles) tend to stack up in the same direction, creating layers that channel the flux in the in-plane direction (upper left panel). On the other hand, spheres organize themselves with a force-chain structure  aligned with the loading direction (upper right panel). Each pillar of the force chain network channels the flux in the transverse direction. Of course, force chains also exist for ellipsoids, but their impact is more limited than that of the particle's ellipticity.
The upper panel of fig. \ref{toy_tortuosity} shows how these two effects impact the electric flux. It is obstructed either by the force chains or by the ellipticity of the graphite particles. 
 This is particularly visible in the bottom left panel, in the regime of high pressures. The tortuosity is lower in the transverse direction for spheres (solid orange curve below dashed orange curve), whereas it is lower in the in-plane direction for ellipsoids (dashed black curve below solid black curve).
 


The elliptical effect is also clearly demonstrated for all particle populations by the variation in the slope of the curves. Indeed, the transverse tortuosity increases more rapidly than the in-plane tortuosity during compression. This is well illustrated by the bottom right panel. Indeed, the slope is approximately the same at $\phi=0.22$ (slope $=-2.9$) and $\phi=0.4$ (slope $=-2.4$) for the dashed curve (in-plane tortuosity), whereas it exhibits important variations for the solid curve, when comparing its value at $\phi=0.22$ (slope $=-4.8$) to its value at $\phi=0.4$ (slope $=-1.1$).
This is because, for all particle types, ellipticity increases during compression. This phenomenon is observed even for spheres, which become flattened under the anisotropic applied load. As a result, the in-plane flux increases more rapidly than the transverse flux, leading to a slower increase in in-plane tortuosity compared to transverse tortuosity, as seen in the bottom panels of fig. \ref{toy_tortuosity}.



\subsection{From simplified shapes to real graphite particles: the role of high-order morphological features}

\begin{figure}[ht!]
    \centering
     \subfloat[Cross sections of the assembly showing the ionic diffusion for the Poisson reconstruction coefficients $\mathrm{PRC}=3$ and $\mathrm{PRC}=6$. The color scale represents the electric potential. For $\mathrm{PRC}=3$, the particle-void interface is smooth, whereas for $\mathrm{PRC}=6$ the interface is irregular and internal porosities are disconnected parts of the mesh of the porous part.]{\begin{adjustbox}{clip,trim=0.cm 7.cm 0cm 1.6cm,max width=1\linewidth}\includegraphics{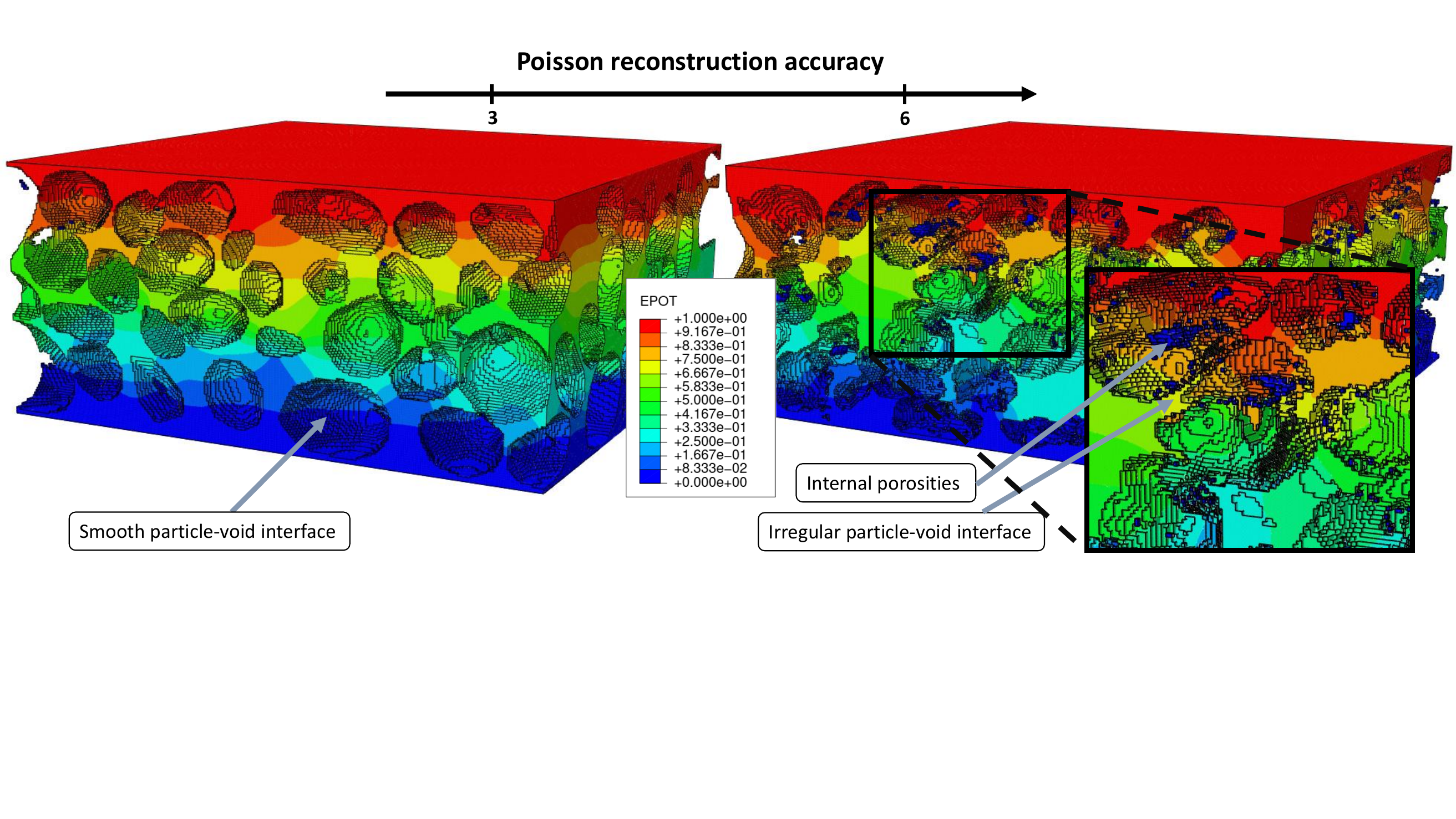}
\end{adjustbox}\label{real_graphite_results_1}}\\
 \subfloat[Results for graphite particle with different Poisson reconstruction accuracy ($\mathrm{PRC}=3$, $\mathrm{PRC}=4$, $\mathrm{PRC}=6$).]{\begin{adjustbox}{clip,trim=0.cm 0.cm 0cm 0cm,max width=0.45\linewidth}
\begin{tikzpicture}
\definecolor{sienna1408675}{RGB}{245,215,69}
\definecolor{darkorange25512714}{RGB}{167,45,95}
\definecolor{forestgreen4416044}{RGB}{75,12,107}
\definecolor{mediumpurple148103189}{RGB}{0,0,3}
\definecolor{steelblue31119180}{RGB}{238,108,34}

\definecolor{darkgray176}{RGB}{176,176,176}
\definecolor{darkgray130}{RGB}{50,50,50}
\definecolor{crimson2143940}{RGB}{238,108,34}
\definecolor{darkorange25512714}{RGB}{167,45,95}
\definecolor{lightgray204}{RGB}{204,204,204}

\begin{axis}[
name=ax1,
tick align=outside,
tick pos=left,
unbounded coords=jump,
x grid style={darkgray176},
xlabel={Porosity $\phi$.},
xmin=0.13,
xmax=0.59,
xtick style={color=black},
y grid style={darkgray176},
ylabel={Tortuosity $\tau$.},
ymin=1.2, ymax= 4.35,
ytick style={color=black},
ymajorgrids,
xmajorgrids,
legend style={fill opacity=0.9, draw opacity=1, text opacity=1, draw=lightgray204, at={(0.99, 0.99)}, font=\scriptsize},
]

\fill[red!10,  fill opacity=0.8] (axis cs:0,0.44) rectangle (axis cs:0.44,5);

\fill[blue!10,  fill opacity=0.8] (axis cs:0.44,0) rectangle (axis cs:2,5);

\node[
    text=red,
    font=\bfseries\footnotesize,
    text opacity=1,
    draw=white, 
    line width=1.5pt, 
    inner sep=2pt, 
    fill=white, 
    fill opacity=1, 
    rounded corners=2pt 
] at (axis cs:0.355, 2.6) {High pressure};

\node[
    text=blue,
    font=\bfseries\footnotesize,
    text opacity=1,
    draw=white, 
    line width=1.5pt, 
    inner sep=2pt, 
    fill=white, 
    fill opacity=1, 
    rounded corners=2pt 
] at (axis cs:0.515, 2.6) {Low pressure};


\addplot [semithick, sienna1408675, line width=1.5pt, dashed]
table {%
0.5145776302820956 1.260889448596321
0.4105439906290546 1.4248983687485506
0.4022927738099134 1.4521679765994302
0.38600332307274177 1.48457902757527
0.3658104752932971 1.541410460431568
0.3400864262061095 1.6119908524073032
0.31280088696675096 1.6842044951341988
0.28842447306767954 1.7567101087305015
0.26750178954316384 1.8221391516957572
0.2427498748621116 1.8869954447933488
0.22235033903641024 1.9500567836318383
};

\addplot [semithick, sienna1408675, line width=1.5pt]
table {%
0.51366107436139 1.703400237015978
0.45184809095217215 1.6049477280709032
0.42531251302001966 1.592065861396594
0.41772017327283595 1.6136328519894314
0.41443165921314057 1.6192382053823844
0.4141422173039187 1.6316702354561259
0.4029084799413112 1.6353941900583508
0.3870507756501634 1.6517004963881132
0.3674254753769398 1.705771994144582
0.33902420858144555 1.7506784604610355
0.3154929867064581 1.8420392462928494
0.2887634773333431 1.9153418097576616
0.26825860049959727 2.0207108418205726
0.24439596174965522 2.1218768088628237
0.22466455334750426 2.2318562293140465
};

\addplot [semithick, steelblue31119180, line width=1.5pt, dashed]
table {%
0.54831369342406 1.2201274928669217
0.4057982623635568 1.4754126345638898
0.3843501840254539 1.5315751057824518
0.3591704278810378 1.6130482405271411
0.326219951395306 1.739274428568225
0.2922184837249978 1.8669729440764105
0.26369186007214307 2.003844366520771
0.2320299780633448 2.1504909057387005
0.2068348249998024 2.3046335564903213
0.1826379239000335 2.4716196872556755
0.16032562980266987 2.6383385238792973
};

\addplot [semithick, steelblue31119180, line width=1.5pt]
table {%
0.5487023061578742 1.8557212291477096
0.4480026240783255 1.7304383459888126
0.42678108845047763 1.7468496749166087
0.41841065493624346 1.7682608656093868
0.4101143183440037 1.7729103135866844
0.4061145259258433 1.7831195779642872
0.3854148055503287 1.829790505504323
0.3605538846182525 1.9129345435056202
0.3251400334986673 2.0169766343471576
0.2950042840651469 2.17062329214819
0.2642968699432982 2.33473328293885
0.23365197790543427 2.5088725848313373
0.20920214758162536 2.7535310647166393
0.18375720288560407 2.9680998500279068
0.1644166159633448 3.2599340080968684
};

\addplot [semithick, black, line width=1.5pt, dashed]
table {%
0.5687911754148598 1.2371022997941536
0.44770403190155333 1.4670373818652522
0.4176753091995479 1.554009916930965
0.3793113216612011 1.6858325772075449
0.3340064218829469 1.8785715199760435
0.2890025252478886 2.1172839893696884
0.2505010183955113 2.3929509094328445
0.21596564994345183 2.722760092670622
0.18648611418661395 3.0969073305024204
0.1616816241900038 3.5430613004153186
0.1394488167967571 4.098988838348294
};

\addplot [semithick, black, line width=1.5pt]
table {%
0.5703682260146787 1.7004516015491045
0.4990480392046335 1.6806713191995473
0.470191815287051 1.6936082824875458
0.4625460084144039 1.7107821058018573
0.45587316083774027 1.7290745187809666
0.4493122058120165 1.7461550335022256
0.4205351156221983 1.847370649279133
0.3839422084062405 1.9790242295741594
0.3355346227743115 2.155742813843817
0.29145549215447814 2.385075445070853
0.2511425228677103 2.6293201442473997
0.2177091117214094 2.947818461481269
0.1892627815863691 3.329175379819826
0.16537908597582937 3.7737405377742435
0.14409286977776914 4.2929818327485085
};

\addlegendentry{In-plane, real part. ($\mathrm{PRC} = 3$).}
\addlegendentry{Transverse, real part. ($\mathrm{PRC} = 3$).}
\addlegendentry{In-plane, real part. ($\mathrm{PRC} = 4$).}
\addlegendentry{Transverse, real part. ($\mathrm{PRC} = 4$).}
\addlegendentry{In-plane, real part. ($\mathrm{PRC} = 6$).}
\addlegendentry{Transverse, real part. ($\mathrm{PRC} = 6$).}

\end{axis}

\end{tikzpicture}
\end{adjustbox}\label{real_graphite_results_2}}\quad
 \subfloat[Best fitting curves of the form $y = \frac{A}{x}$ and $y = \frac{A}{\sqrt{x}}$, for both the in-plane and the transverse tortuosity of the sample with $\mathrm{PRC}=6$. $R^2$ is the coefficient of determination, ranging from $0$ (inaccurate fit) to $1$ (accurate fit).]{\begin{adjustbox}{clip,trim=0.cm 0.cm 0cm 0cm,max width=0.48\linewidth}
\begin{tikzpicture}
\definecolor{sienna1408675}{RGB}{245,215,69}
\definecolor{darkorange25512714}{RGB}{167,45,95}
\definecolor{forestpurple4416044}{RGB}{75,12,107}
\definecolor{mediumcyan148103189}{RGB}{0,0,3}
\definecolor{steelcyan31119180}{RGB}{238,108,34}

\definecolor{darkgray176}{RGB}{176,176,176}
\definecolor{darkgray130}{RGB}{50,50,50}
\definecolor{crimson2143940}{RGB}{238,108,34}
\definecolor{darkorange25512714}{RGB}{167,45,95}
\definecolor{lightgray204}{RGB}{204,204,204}

\begin{axis}[
name=ax1,
tick align=outside,
tick pos=left,
unbounded coords=jump,
x grid style={darkgray176},
xlabel={Porosity $\phi$.},
xtick style={color=black},
y grid style={darkgray176},
ylabel={Tortuosity $\tau$.},
xmin=0.13,
xmax=0.59,
ymin=1.1, ymax= 4.7,
ytick style={color=black},
ymajorgrids,
xmajorgrids,
xmode=log,
ymode=log,
legend style={fill opacity=0.9, draw opacity=1, text opacity=1, draw=lightgray204, at={(0.99, 0.99)}, font=\scriptsize},
]

\addplot [semithick, purple, line width=1.5pt]
table {%
0.5703682260146787 1.1787506557410035
0.4990480392046335 1.347208820818453
0.470191815287051 1.42988860837185
0.4625460084144039 1.4535244239450644
0.45587316083774027 1.4748004010438687
0.4493122058120165 1.4963357588151562
0.4205351156221983 1.5987295601555378
0.3839422084062405 1.7511018734290003
0.3355346227743115 2.0037333699564437
0.29145549215447814 2.3067738935325646
0.2511425228677103 2.6770533032463875
0.1892627815863691 3.5523197682785015
0.16537908597582937 4.0653382286010284
0.14409286977776914 4.6658930553992075
};

\addplot [semithick, cyan, line width=1.5pt]
table {%
0.5703682260146787 1.793351051466237
0.4990480392046335 1.9172193207216948
0.470191815287051 1.975174368531482
0.4625460084144039 1.9914321077179105
0.45587316083774027 2.0059539627029355
0.4493122058120165 2.02054657372194
0.4205351156221983 2.0885353989900026
0.3839422084062405 2.1857981015005503
0.3355346227743115 2.3381604145055253
0.29145549215447814 2.5087469178838653
0.2511425228677103 2.702606689351461
0.1892627815863691 3.113223961412887
0.16537908597582937 3.3304481753416844
0.14409286977776914 3.5679743882248607
};


\addplot [mark=*, black, line width=1.5pt, only marks]
table {%
0.5703682260146787 1.7004516015491045
0.4990480392046335 1.6806713191995473
0.470191815287051 1.6936082824875458
0.4625460084144039 1.7107821058018573
0.45587316083774027 1.7290745187809666
0.4493122058120165 1.7461550335022256
0.4205351156221983 1.847370649279133
0.3839422084062405 1.9790242295741594
0.3355346227743115 2.155742813843817
0.29145549215447814 2.385075445070853
0.2511425228677103 2.6293201442473997
0.2177091117214094 2.947818461481269
0.1892627815863691 3.329175379819826
0.16537908597582937 3.7737405377742435
0.14409286977776914 4.2929818327485085
};


\addlegendentry{$y = \frac{0.67}{x}$, $R^2 =0.89$.}
\addlegendentry{$y = \frac{1.35}{\sqrt{x}}$, $R^2 = 0.86$.}
\addlegendentry{Transverse, real part. (6).}
\end{axis}

\begin{axis}[
    hide axis,                
    scale only axis=false,     
    legend style={fill opacity=0.9, draw opacity=1, text opacity=1, draw=lightgray204, at={(0.58, 0.25)}, font=\scriptsize},
    xmin=0.13,
xmax=0.59,
ymin=1.1,
ymax= 4.7,
    xmode=log,
    ymode=log,
]

\addplot [semithick, purple, line width=1.5pt, dashed]
table {%
0.5687911754148598 1.038283440419391
0.44770403190155333 1.3191001563724827
0.4176753091995479 1.4139367242505156
0.3793113216612011 1.5569439264389289
0.3340064218829469 1.7681290532099259
0.2890025252478886 2.043464699775126
0.2505010183955113 2.3575411480263755
0.21596564994345183 2.7345388428417348
0.18648611418661395 3.1668119691687
0.1616816241900038 3.652650457023567
0.1394488167967571 4.235005158564125
};

\addplot [semithick, cyan, line width=1.5pt, dashed]
table {%
0.5687911754148598 1.6649083756554073
0.44770403190155333 1.8765980481279876
0.4176753091995479 1.9428861914481403
0.3793113216612011 2.0387729376533312
0.3340064218829469 2.1726479221324704
0.2890025252478886 2.3356939954641263
0.2505010183955113 2.5087767438158477
0.21596564994345183 2.7019320488885055
0.18648611418661395 2.9076592716476988
0.1616816241900038 3.1227443510469852
0.1394488167967571 3.3624771845625623
};


\addplot [mark=o, black, line width=1.5pt, only marks]
table {%
0.5687911754148598 1.2371022997941536
0.44770403190155333 1.4670373818652522
0.4176753091995479 1.554009916930965
0.3793113216612011 1.6858325772075449
0.3340064218829469 1.8785715199760435
0.2890025252478886 2.1172839893696884
0.2505010183955113 2.3929509094328445
0.21596564994345183 2.722760092670622
0.18648611418661395 3.0969073305024204
0.1616816241900038 3.5430613004153186
0.1394488167967571 4.098988838348294
};
\addlegendentry{$y = \frac{0.59}{x}$, $R^2: 0.98$.}
\addlegendentry{$y = \frac{1.25}{\sqrt{x}}$, $R^2 = 0.82$.}
\addlegendentry{In-plane, real part. (6).}
\end{axis}

\end{tikzpicture}
\end{adjustbox}\label{real_graphite_results_3}}

\caption{\textbf{Tortuosity in an assembly of real graphite particles} of different Poisson reconstruction accuracy. The bottom panel shows the evolution of tortuosity during compression, for all the Poisson reconstruction parameters, in the in-plane and transverse direction. The upper panel gives an illustration of the electric potential in cross sections of the sample for all the different cases plotted in the bottom panels. It shows in particular the variation of particle smoothness with the Poisson reconstruction coefficient.}
\label{real_graphite_results}
\end{figure}

Based on the results of the previous section, which highlights the negligible effect of first-order volume-preserving and inertia-preserving transformations on the diffusion properties, a second study presented in fig. \ref{real_graphite_results} is carried out to evaluate the effects of high-order morphological properties of real graphite particles. To this end, the microscopic shape of the particle interface (surface roughness) is varied by increasing the $\mathrm{PRC}$ (from $\mathrm{PRC}=3$: smooth surface, to $\mathrm{PRC} = 6$: rough surface) for the real graphite particles.

The upper panels of fig. \ref{real_graphite_results} (fig. \ref{real_graphite_results_1}) illustrate the ionic diffusion and the visual appearance of the void-particle interface, on cross-sections of a sample composed of real graphite particles with $\mathrm{PRC} = 3$ (left panel) and $\mathrm{PRC}=6$ (right panel). The bottom left panel (fig. \ref{real_graphite_results_2}) shows the quantitative results for tortuosity $\tau$ as a function of porosity $\phi$ during compression for all the Poisson reconstruction coefficients available. The bottom right panel (fig. \ref{real_graphite_results_3}) shows a fit of the results obtained for the $\mathrm{PRC}=6$ using curves of the form $y=\frac{A}{x}$ and $y=\frac{A}{\sqrt{x}}$, for both the in-plane and transverse direction.

\paragraph{Morphology-independent properties:} Some of the physical effects previously observed for first-order morphological approximations remain valid even when higher-order transformations are added to the particle shape. As shown in the bottom left panel, the distinction between two compression regimes - a high-pressure regime (porosity $\phi \geq 0.42$) and a low-pressure regime (porosity $\phi \geq 0.42$) - separated by a change in the slope of the solid curves, is still relevant. This is because it is inherently linked to the granular nature of the active material and the irregular upper layer of the particle bed. However, this effect is less pronounced than for spheres or ellipsoids due to the particle roughness, which restricts relative particle movement and thus limits the decompaction phenomenon. 
Additionally, the faster increase in transverse tortuosity compared to in-plane tortuosity - resulting from particle flattening under the applied load - persists even after incorporating higher-order morphologies. This is clearly illustrated in the bottom right panel: near $\phi = 10^{-0.8} \simeq 0.16$, the solid black dots are parallel to the hollow points (indicating the same slope), whereas at $\phi = 10^{-0.4} \simeq 0.40$, they are no longer parallel (indicating a change in slope).


\paragraph{Effect of high-order morphological features:} Nevertheless, unlike first-order shape transformations, high-order transformations (surface roughness variations) have a significant impact on the diffusion properties as illustrated in
the bottom left panel of fig. \ref{real_graphite_results}. The results are indeed highly sensitive to the level of Poisson reconstruction accuracy. While at the end of the compression the transverse tortuosity is around $2.1$ for $\mathrm{PRC}=3$ (solid yellow curve), it rises to almost $4.2$ for $\mathrm{PRC}=6$ (solid black curve). Tortuosity also doubles in the in-plane direction when the $\mathrm{PRC}$ is varied from 3 to 6 (dashed yellow and black curves).
This indicates that the ionic flux is blocked in an important manner by the roughness of the particles surface, as illustrated by the upper panels of fig. \ref{real_graphite_results}. When the Poisson reconstruction coefficient increases from $\mathrm{PRC}=3$ (upper left panel) to $\mathrm{PRC}=6$ (upper right panel), the initially smooth particle-void interface becomes increasingly irregular, even showing the presence of internal porosities in the sample (dark blue elements in the zoom of the upper right panel). Quantitatively, the active material surface $S_0$ increases by $36\%$ when the Poisson reconstruction coefficient is varied: $S_0 = 294755\; \text{µm}^2$ for $\mathrm{PRC}=3$, $S_0 = 307049 \;\text{µm}^2$ for $\mathrm{PRC}=4$, and $S_0 = 401226 \;\text{µm}^2$ for $\mathrm{PRC} = 6$. The particle roughness which is responsible for the increase in active surface also deviates the flux near the particle-void interface and increases the length of the diffusion pathways. 

The bottom right panel of fig. \ref{real_graphite_results} shows that particles with a rough surface ($\mathrm{PRC} = 6$) yield results that differ significantly from predictions made for spherical morphologies by effective models, such as the Bruggeman model \cite{TJADEN201644}, which predicts $\tau = \frac{1}{\sqrt{\phi}}$. The bottom right panel shows the best-fitting curves for the numerical results (black points) for the transverse tortuosity (solid points and curves) and the in-plane tortuosity (hollow points and dotted curves), in the form of $y=\frac{A}{x}$ (red curves) and $y = \frac{A}{\sqrt{x}}$ (blue curves). For both the in-plane and transverse directions, at low porosity ($\phi \simeq 0.2$), the numerical results exhibit slopes of $-0.84$ (transverse direction) and $-0.92$ (in-plane direction), which are closer to $-1$ than to $-0.5$ (Bruggeman model prediction). For comparison, for smoother particles, the slopes are in good agreement with the Bruggeman model: $-0.37$ (in-plane) and $-0.53$ (transverse) for $\mathrm{PRC}=3$, $-0.53$ (in-plane) and $-0.66$ (transverse) for $\mathrm{PRC}=4$.

 \begin{figure}[ht!]
    \centering
 \subfloat{\begin{adjustbox}{clip,trim=0.cm 0.cm 0cm 0cm,max width=0.9\linewidth}\begin{tikzpicture}
\definecolor{sienna1408675}{RGB}{230,200,59}
\definecolor{darkorange25512714}{RGB}{167,45,95}
\definecolor{forestgreen4416044}{RGB}{75,12,107}
\definecolor{mediumpurple148103189}{RGB}{0,0,3}
\definecolor{steelblue31119180}{RGB}{238,108,34}
\definecolor{lightgray204}{RGB}{204,204,204}

 \pgfplotsset{every axis/.style={ymin=0},
                 y axis style/.style={
                            yticklabel style=#1,
                            ylabel style=#1,
                            y axis line style=#1,
                            ytick style=#1}}
\begin{axis}[ scale only axis, xmin=0,xmax=120, ymin=0.2, ymax=0.55, axis y line*=left, xlabel=Pressure (MPa)., ylabel=Porosity., y axis style=black, legend style={fill opacity=0.9, draw opacity=1, text opacity=1, draw=lightgray204, at={(0.67, 0.99)}}, xmajorgrids, ymajorgrids]

\fill[blue!10,  fill opacity=0.8] (axis cs:0,0) rectangle (axis cs:5,5);

\fill[red!10,  fill opacity=0.8] (axis cs:5,0) rectangle (axis cs:130,5);

  \addplot[smooth, black, draw, line width=1.5pt] table {%
0 0.5145776302820956
7.2 0.4105439906290546
14.4 0.4022927738099134
24.8 0.38600332307274177
38.4 0.3658104752932971
52 0.3400864262061095
65.6 0.31280088696675096
79.2 0.28842447306767954
92.8 0.26750178954316384
106.4 0.2427498748621116
120 0.22235033903641024
};



\node[
    text=blue,
    font=\bfseries\footnotesize,
    text opacity=1,
    draw=white, 
    line width=1.5pt, 
    inner sep=2pt, 
    fill=white, 
    fill opacity=1, 
    rounded corners=2pt 
] at (axis cs:17, 0.35) {Low pressure};

\node[
    text=red,
    font=\bfseries\footnotesize,
    text opacity=1,
    draw=white, 
    line width=1.5pt, 
    inner sep=2pt, 
    fill=white, 
    fill opacity=1, 
    rounded corners=2pt 
] at (axis cs:100, 0.35) {High pressure};
\end{axis}


%

%
\begin{axis}[steelblue31119180, scale only axis, xmin=0,xmax=120,ymin=0.998, ymax=1.35, axis y line*=right, axis x line=none, ylabel=Surface ratio $\frac{S}{S_0}$.]%
\pgfplotsset{every outer y axis line/.style={xshift=0cm}, every tick/.style={xshift=0cm}, every y tick label/.style={xshift=0cm} }
    \addplot[smooth, steelblue31119180, line width = 1.5pt ] table {%
0 1.0
7.2 0.9997086998128846
14.4 0.9998160678972584
24.8 1.0008864494953866
38.4 1.003825333196253
52 1.0082781628891644
65.6 1.0134744180456845
79.2 1.0193372874000604
92.8 1.0253458242031783
106.4 1.031388751361723
120 1.0372963792716356
};

\end{axis}

\begin{axis}[forestgreen4416044, scale only axis, xmin=0,xmax=120, ymin=1.2, ymax=4.4, axis y line*=right, axis x line=none, ylabel=Tortuosity (in plane)., dashed]%
\pgfplotsset{every outer y axis line/.style={xshift=2cm}, every tick/.style={xshift=2cm}, every y tick label/.style={xshift=2cm} }
 \addplot[smooth,forestgreen4416044, line width = 1.5pt  ] table {%
0 1.2371022997941536
7.2 1.4670373818652522
14.4 1.554009916930965
24.8 1.6858325772075449
38.4 1.8785715199760435
52 2.1172839893696884
65.6 2.3929509094328445
79.2 2.722760092670622
92.8 3.0969073305024204
106.4 3.5430613004153186
120 4.098988838348294
};

\end{axis}

\begin{axis}[forestgreen4416044, scale only axis, xmin=0,xmax=120, ymin=1.2, ymax=4.4, axis y line*=right, axis x line=none, ylabel=Tortuosity (transverse). ]%
\pgfplotsset{every outer y axis line/.style={xshift=4cm}, every tick/.style={xshift=4cm}, every y tick label/.style={xshift=4cm},  }
    \addplot[smooth, forestgreen4416044, line width = 1.5pt  ] table {%
0 1.7004516015491045
1.44 1.6806713191995473
2.88 1.6936082824875458
4.32 1.7107821058018573
5.76 1.7290745187809666
7.2 1.7461550335022256
14.4 1.847370649279133
24.8 1.9790242295741594
38.4 2.155742813843817
52 2.385075445070853
65.6 2.6293201442473997
79.2 2.947818461481269
92.8 3.329175379819826
106.4 3.7737405377742435
120 4.2929818327485085
};

\end{axis}

\end{tikzpicture}
\end{adjustbox}}
\caption{\textbf{Evolution of microstructural properties} during the compression of the sample of graphite particles with $\mathrm{PRC} = 6$. The porosity, surface ratio, in-plane and transverse tortuosity are plotted as a function of pressure.}
\label{micro_prop}
\end{figure}
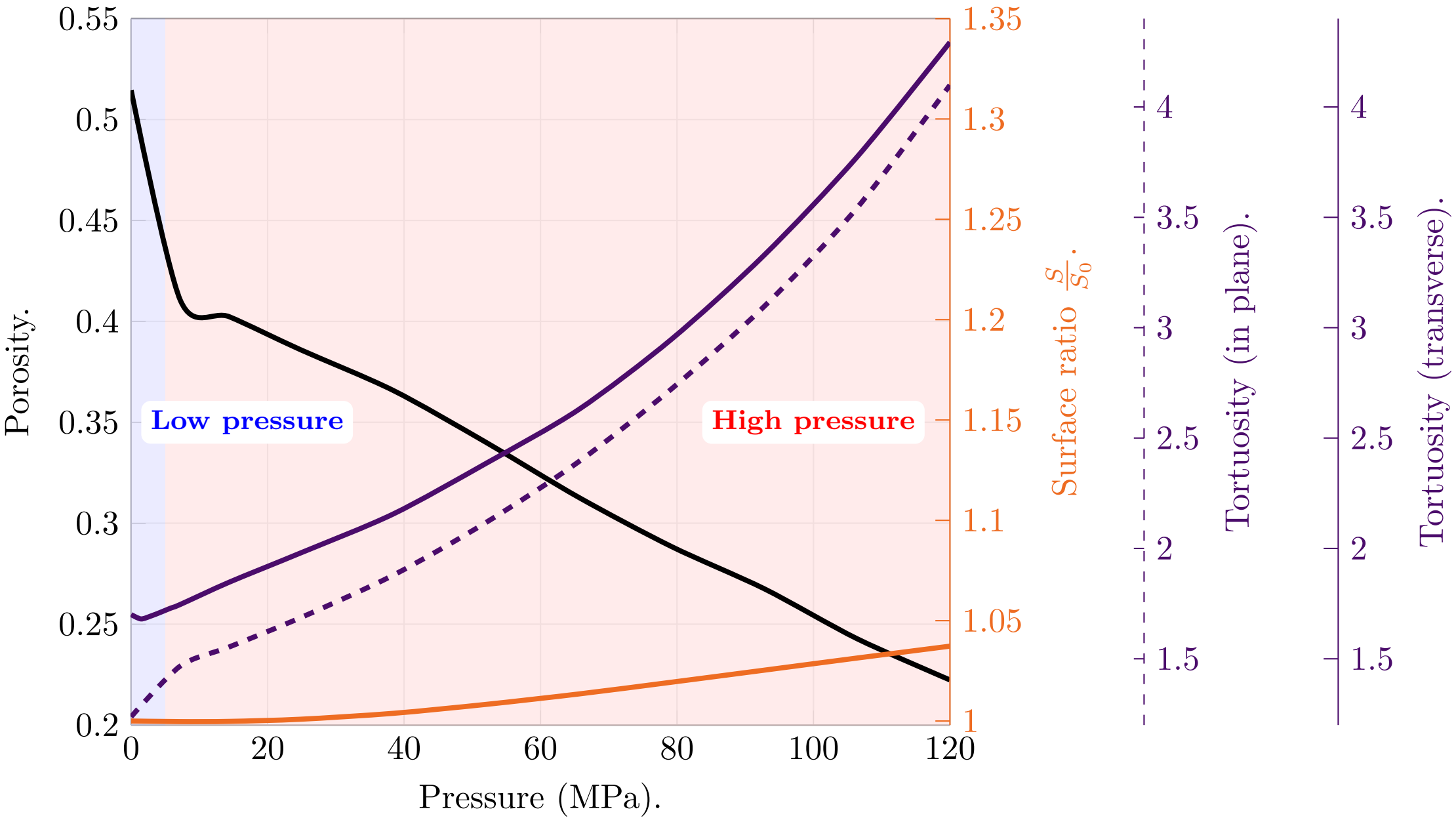

The invalidity of the Bruggeman model for real graphite particles potentially has a significant impact on the manufacturer's understanding of diffusion properties during cycling. Indeed, the microstructural properties are usually measured at the manufacturing stage of the battery and their values during cycling (pressure usually increases as swelling and degradation mechanisms occur) are then deduced from the Bruggeman model. Since the model is not valid for real graphite particles, as shown in fig. \ref{real_graphite_results}, tortuosity might be underestimated by the manufacturer, leading to overestimated battery performance in the fast charge and discharge regimes. To this end, fig. \ref{micro_prop} summarizes the dependency of all the microstructural variables (porosity, surface, tortuosity) relevant for understanding the evolution of diffusion properties as a function of applied pressure, for $\mathrm{PRC}=6$. They give quantitative guidelines for anticipating the effect of a pressure variation on battery performance.

\subsection{Experimental tortuosity measurement: the role of binder}

An experimental workflow is then designed to compare as close as possible the numerical predictions of the digital twin with the electrochemical properties of real graphite electrodes. Symmetric cells are built using the very same electrode from which graphite particles have been imaged. The cells are then placed in a mechanical test bench that can apply a uniform pressure up to 100 bars on the samples, and track their thickness variation with 50 nm displacement accuracy. The cells are simultaneously connected to an electrochemical test bench, to apply the electrochemical impedance spectroscopy (EIS) characterization technique and measure the electrode tortuosity at different pressure levels. More details about the experimental setup are given in appendix XXX. The fig. \ref{numerical_twin} shows the steps of the experimental workflow that have a direct counterpart in the digital twin. The electrode drying during the manufacturing process correspond to the sedimentation step, the cells compression to the calendaring simulation, and the tortuosity measurement using EIS to the numerical  computation of tortuosity using the effective diffusion method.


 \begin{figure}[ht!]
    \centering
         \subfloat{\begin{adjustbox}{clip,trim=0.cm 1.48cm 0cm 0cm,max width=1.\linewidth}\includegraphics{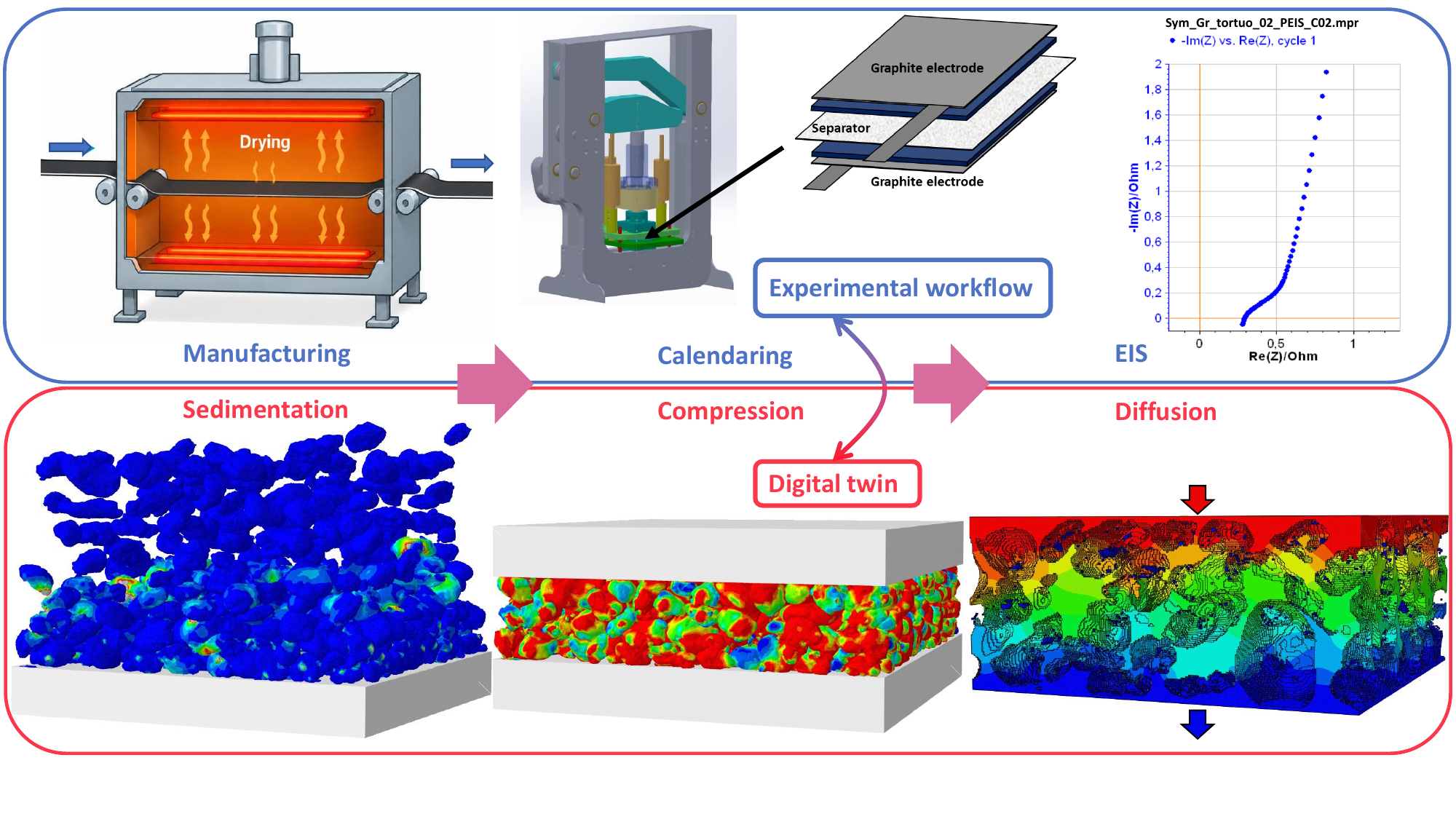}
\end{adjustbox}}
\caption{\textbf{EIS measurements} for investigating tortuosity variations during compression. The experimental workflow starts with battery manufacturing, in which the slurry is applied to the current collector and dried. The electrode is then calendared and assembled into symmetric cells. A uniform pressure up to 100 bars is applied on the sample using a home-made mechanical test bench, with simultaneous impedance (EIS) measurement to obtain the tortuosity. The equivalent steps of the digital twin are the active particle sedimentation, followed by a mechanical compression and a diffusion simulation. Note that two of the experimental steps, calendaring and symmetric cells compression are represented by a single numerical step.}
\label{numerical_twin}
\end{figure}

\begin{figure}[ht!]
    \centering
\subfloat{\begin{adjustbox}{clip,trim=0.cm 0.cm 0cm 0cm,max width=0.9\linewidth}
\begin{tikzpicture}
\definecolor{sienna1408675}{RGB}{245,215,69}
\definecolor{darkorange25512714}{RGB}{167,45,95}
\definecolor{forestgreen4416044}{RGB}{75,12,107}
\definecolor{mediumpurple148103189}{RGB}{0,0,3}
\definecolor{steelblue31119180}{RGB}{238,108,34}

\definecolor{darkgray176}{RGB}{176,176,176}
\definecolor{darkgray130}{RGB}{50,50,50}
\definecolor{crimson2143940}{RGB}{238,108,34}
\definecolor{darkorange25512714}{RGB}{167,45,95}
\definecolor{lightgray204}{RGB}{204,204,204}

\begin{axis}[
name=ax1,
tick align=outside,
tick pos=left,
unbounded coords=jump,
x grid style={darkgray176},
xlabel={Porosity $\phi$.},
xmin=0.13,
xmax=0.59,
xtick style={color=black},
y grid style={darkgray176},
ylabel={Tortuosity $\tau$.},
ymin=1.2, ymax= 12,
ytick style={color=black},
ymajorgrids,
xmajorgrids,
legend style={fill opacity=0.9, draw opacity=1, text opacity=1, draw=lightgray204, at={(2.3, 0.2)}}, 
]





\addplot [semithick, steelblue31119180, line width=1.5pt, only marks]
table {%
0.334990924137498	5.9052051739367
0.324510797953455	5.9855505130237
0.316981109445884	6.10208872497096
0.31046195007794	6.19649126423766
0.304914929901834	6.29184769636293
0.299732980479169	6.3681705495048
0.294512303190662	6.45243505390041
0.288770881572065	6.59346620643346
0.282293516574443	6.76647116483777
0.283277207765969	6.77279775106221
0.2845828214164	6.75772797622288
0.286254875686004	6.73342289447009
0.288519018635559	6.68933048894567
0.291739966496928	6.60433942446512
0.296768491392606	6.47990623790122
0.305135083319041	6.32111194469968
0.324952767284265	6.02202748079898
0.325236755535568	6.00527157488707
0.315751922749374	6.10916831685421
0.308393163529294	6.56330928047044
};

\addplot [semithick, forestgreen4416044, line width=1.5pt, only marks]
table {%
0.288972243568648	6.68739141673339
0.282584862530302	6.85811186296103
0.283570444949887	6.86443770254701
0.284888388014223	6.84566715387314
0.286396306469227	6.80536511333722
0.288784132576627	6.74331923730436
0.291905502451574	6.67260504264117
0.296833259988668	6.57521908622034
0.305135083319041	6.39129424118875
0.324666150407867	6.08403308630366
0.324926504199409	6.0592414482065
0.31552371900264	6.1734268864775
0.308215189562112	6.28492172464557
0.302208598262442	6.40065731504664
0.296885066276152	6.50749122881417
0.292524918144033	6.58727637508939
0.288442098618486	6.68095017203301
0.284556004870359	6.81571744990529
0.280461804433787	6.91600297828801
0.281620899730982	6.92818553429623
0.282878666398621	6.8903232793321
0.284518458328301	6.85300055524161
0.286710988875899	6.80917676596836
0.289863753055795	6.73175793777117
0.294905836361274	6.60996055656005
0.303006164426915	6.43644020644826
0.321721464432566	6.11366026850226

};

\addplot [semithick, black, line width=1.5pt]
table {%
0.5703682260146787 1.7004516015491045
0.4990480392046335 1.6806713191995473
0.470191815287051 1.6936082824875458
0.4625460084144039 1.7107821058018573
0.45587316083774027 1.7290745187809666
0.4493122058120165 1.7461550335022256
0.4205351156221983 1.847370649279133
0.3839422084062405 1.9790242295741594
0.3355346227743115 2.155742813843817
0.29145549215447814 2.385075445070853
0.2511425228677103 2.6293201442473997
0.2177091117214094 2.947818461481269
0.1892627815863691 3.329175379819826
0.16537908597582937 3.7737405377742435
0.14409286977776914 4.2929818327485085
};

\addplot [semithick, black, dashed, line width=1.5pt]
table {%
0.5703682260146787 4.66124483358132
0.4990480392046335 4.61559916013532
0.470191815287051 4.64031006061113
0.4625460084144039 4.68617432421412
0.45587316083774027 4.73042319212112
0.4493122058120165 4.77332110111971
0.4205351156221983 5.06312423002821
0.3839422084062405 5.42511311132013
0.3355346227743115 5.90926242746121
0.29145549215447814 6.53714115221381
0.2511425228677103 7.21154232227015
0.2177091117214094 8.07130300311121
0.1892627815863691 9.11822013191721
0.16537908597582937 10.34794722821211
0.14409286977776914 11.77314522483161
};


\addlegendentry{Tortuosity $\tau_{\mathrm{EIS}}$ (EIS exp. result, first sample).}
\addlegendentry{Tortuosity $\tau_{\mathrm{EIS}}$ (EIS exp. result, second sample).}
\addlegendentry{Tortuosity $\tau_{\mathrm{num}}$ (numerical result, $\mathrm{PRC} = 6$).}
\addlegendentry{Scaled numerical tortuosity $2.75 \cdot \tau_{\mathrm{num}}$.}

 \coordinate (c1) at (axis cs:0.345,5.7);
  \coordinate (c2) at (axis cs:0.27,7.1);
  \draw (c1) rectangle (c2);

\draw[<->, black, line width=2pt, dashed] (axis cs:0.3,2.5) -- (axis cs:0.3,6);
\node[black, font=\bfseries\footnotesize, anchor=south] at (axis cs:0.32,4) {Gap EIS - numerical results};

\end{axis}

 \begin{axis}[
   name=ax2,
   width = 8cm,
   height=5.5cm,
legend style={fill opacity=0.8, draw opacity=1, text opacity=1, draw=lightgray204},
log basis y={10},
tick align=outside,
tick pos=left,
x grid style={darkgray130}, 
xmajorgrids,
   at={($(ax1.south west)+(8cm,1.8cm)$)},
   xmajorgrids=true,
   xtick style={color=black},
y grid style={darkgray130},
xmin=0.275,
xmax=0.34,
ymin=5.8,
ymax=7.,
ymajorgrids,
ytick style={color=black}
 ]
\addplot [semithick, steelblue31119180, line width=1.5pt, only marks]
table {%
0.334990924137498	5.9052051739367
0.324510797953455	5.9855505130237
0.316981109445884	6.10208872497096
0.31046195007794	6.19649126423766
0.304914929901834	6.29184769636293
0.299732980479169	6.3681705495048
0.294512303190662	6.45243505390041
0.288770881572065	6.59346620643346
0.282293516574443	6.76647116483777
0.283277207765969	6.77279775106221
0.2845828214164	6.75772797622288
0.286254875686004	6.73342289447009
0.288519018635559	6.68933048894567
0.291739966496928	6.60433942446512
0.296768491392606	6.47990623790122
0.305135083319041	6.32111194469968
0.324952767284265	6.02202748079898
0.325236755535568	6.00527157488707
0.315751922749374	6.10916831685421
0.308393163529294	6.56330928047044
};

\addplot [semithick, forestgreen4416044, line width=1.5pt, only marks]
table {%
0.288972243568648	6.68739141673339
0.282584862530302	6.85811186296103
0.283570444949887	6.86443770254701
0.284888388014223	6.84566715387314
0.286396306469227	6.80536511333722
0.288784132576627	6.74331923730436
0.291905502451574	6.67260504264117
0.296833259988668	6.57521908622034
0.305135083319041	6.39129424118875
0.324666150407867	6.08403308630366
0.324926504199409	6.0592414482065
0.31552371900264	6.1734268864775
0.308215189562112	6.28492172464557
0.302208598262442	6.40065731504664
0.296885066276152	6.50749122881417
0.292524918144033	6.58727637508939
0.288442098618486	6.68095017203301
0.284556004870359	6.81571744990529
0.280461804433787	6.91600297828801
0.281620899730982	6.92818553429623
0.282878666398621	6.8903232793321
0.284518458328301	6.85300055524161
0.286710988875899	6.80917676596836
0.289863753055795	6.73175793777117
0.294905836361274	6.60996055656005
0.303006164426915	6.43644020644826
0.321721464432566	6.11366026850226

};

\addplot [semithick, black, line width=1.5pt]
table {%
0.5703682260146787 1.7004516015491045
0.4990480392046335 1.6806713191995473
0.470191815287051 1.6936082824875458
0.4625460084144039 1.7107821058018573
0.45587316083774027 1.7290745187809666
0.4493122058120165 1.7461550335022256
0.4205351156221983 1.847370649279133
0.3839422084062405 1.9790242295741594
0.3355346227743115 2.155742813843817
0.29145549215447814 2.385075445070853
0.2511425228677103 2.6293201442473997
0.2177091117214094 2.947818461481269
0.1892627815863691 3.329175379819826
0.16537908597582937 3.7737405377742435
0.14409286977776914 4.2929818327485085
};

\addplot [semithick, black, dashed, line width=1.5pt]
table {%
0.5703682260146787 4.66124483358132
0.4990480392046335 4.61559916013532
0.470191815287051 4.64031006061113
0.4625460084144039 4.68617432421412
0.45587316083774027 4.73042319212112
0.4493122058120165 4.77332110111971
0.4205351156221983 5.06312423002821
0.3839422084062405 5.42511311132013
0.3355346227743115 5.90926242746121
0.29145549215447814 6.53714115221381
0.2511425228677103 7.21154232227015
0.2177091117214094 8.07130300311121
0.1892627815863691 9.11822013191721
0.16537908597582937 10.34794722821211
0.14409286977776914 11.77314522483161
};


\end{axis}

\draw [dashed] (c1) -- (ax2.south east);
\draw [dashed] (c2) -- (ax2.north west);

\end{tikzpicture}
\end{adjustbox}}
\caption{\textbf{Experimental EIS results for the transverse tortuosity} and comparison with the simulation results obtained with $\mathrm{PRC}=6$.}
\label{exp_results}
\end{figure}
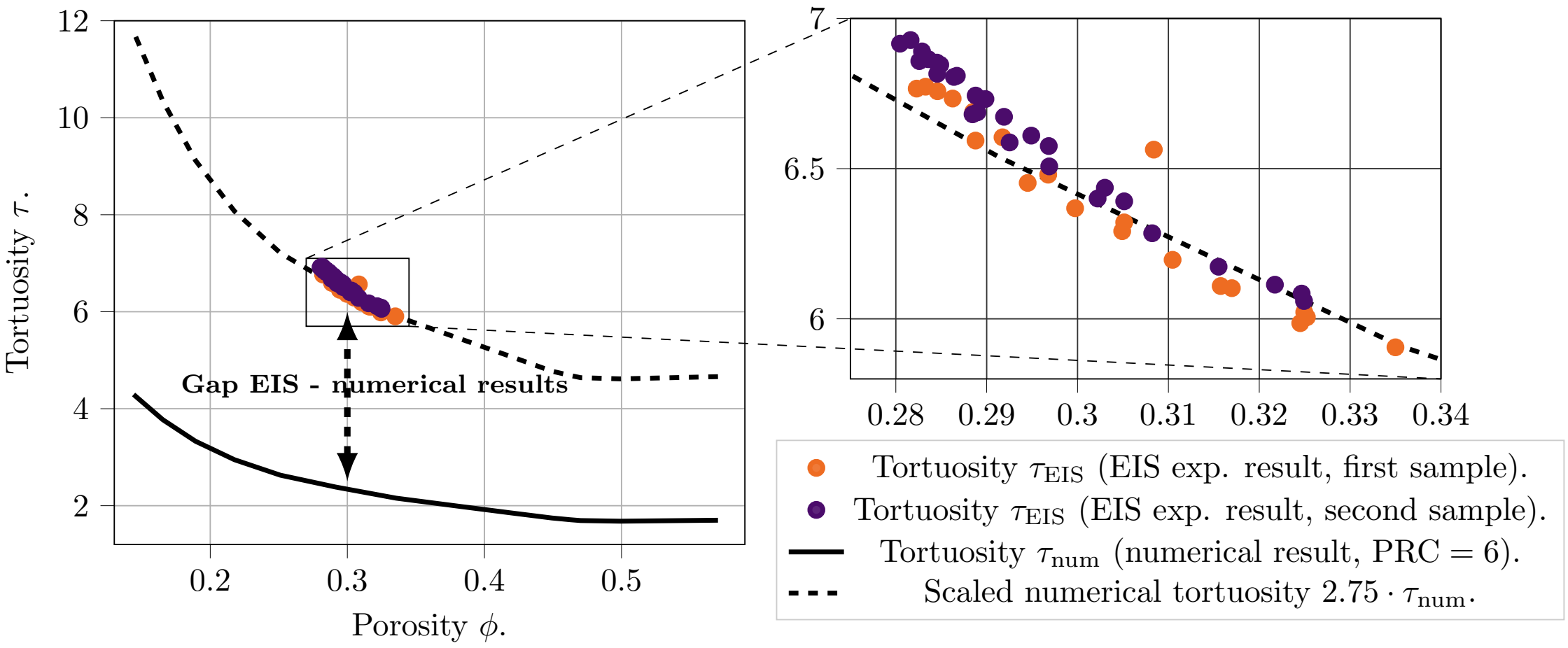

The numerical and experimental results illustrating the evolution of tortuosity during compression are presented in fig. \ref{exp_results}, with a zoomed-in view of the experimental data points. Two symmetric cells made with the same graphite electrode have been tested (purple and orange points) and show the excellent reproducibility of experimental results.
The numerical results are represented by solid and dashed black curves. The solid curve corresponds to the numerical tortuosity results, obtained with a $\mathrm{PRC}$ of $6$. The dashed curve correspond to the numerical results rescaled by a factor $2.75$ to fit the experimental data. It can be observed that the experimental measurements only cover a narrow porosity range compare to the numerical results. The experimental measurements are done with electrodes previously calendared at a few MPa. Their initial porosity is thus close to 33\%, much lower than the porosity obtained after the numerical sedimentation step (close to 55\%). The experimental test bench can press the cells up to 100 bars (10 MPa) whereas the numerical simulation is run up to 120 MPa.

\paragraph{The role of binder:} The most striking observation is the significant discrepancy between the experimental results (orange and purple points) and the numerical results from the digital twin (solid black curve), as indicated by the vertical double-sided arrow.
A plausible explanation for the gap between experimental and numerical results is the role of the binder and inactive materials, which is the main remaining difference between the real electrode and its representation in the digital twin. This hypothesis is strongly supported by the literature on EIS measurements conducted on electrodes with various binder contents, as demonstrated by \cite{Landesfeind_2018}. Since the binder is an ionic insulator, its presence in the porous phase significantly hinders Li-ion transport in the electrolyte domain (the binder blocks some pores and increase the length of the diffusion paths), and should thereby strongly increase tortuosity. A possible interpretation of the results is that the binder is equally dispersed in the pores and reduces the bulk electrolyte diffusivity by a constant factor. Following this hypothesis, the value of $D$ in Eq. \ref{tortuosite} should be replaced by a $D^{\mathrm{eff}}$ accounting for the binder blocking effect at the pore scale.
Fig. \ref{exp_results} shows that tortuosity is increased by a factor of $2.75$ when binder is added, since the experimental results (color points) are accurately fitted by the scaled numerical tortuosity (dashed points). This simple rescaling suggests that the binder geometry does not undergo significant variations during compression. Thus, aside from a constant rescaling adjusted from the experimental data at zero pressure, the digital twin serves as a robust tool to investigate the changes in electrochemical properties when the electrode is compressed. The large advantage of the digital twin is the possibility to go up to very high pressure that are difficult and costly to reach with experiments.



\paragraph{Discussion on the Buggeman's model:}

A lower bound for the slope of the experimental results (color points) can be provided by a comparison with the scaled numerical results (dashed black curve). The slopes present a slight discrepancy, which may arise from the Poisson reconstruction approximation, suggesting that a $\mathrm{PRC}$ of $6$ is still slithly too small to fully resolve the intricate boundary features of the porous phase, even though the main physics is correctly captured.
The results show that the slope of the experimental data is even steeper than that of the scaled numerical results, which follows approximately $\tau \propto \frac{1}{\phi}$ at low porosity (fig. \ref{real_graphite_results_3}). This indicates that the experimental tortuosity depends on porosity as $\tau \geq \frac{1}{\phi}$, a trend consistent with the numerical results. Our work gives a new numerical confirmation that the Bruggeman's model falls far apart for graphite electrodes, as already observed with various experimental protocols \cite{malifarge2017determination}. In particular, the tortuosity might be strongly underestimated when using Bruggeman's model for simulations of operando conditions in an industrial context.

\section{Conclusion}

This work presents a numerical investigation of the evolution of tortuosity in graphite anodes during the compression process.
Based on images obtained through X-ray nanotomography, real graphite particles were constructed and used in compression simulations based on a Finite Element Method (FEM) workflow. This procedure enabled the simulation of the mechanical deformation of graphite particles under high-pressure compression and allowed for a subsequent evaluation of the tortuosity of the resulting porous microstructure.

A key finding of this study is that tortuosity is significantly influenced by high-order shape modifications, especially surface roughness, whereas first-order changes like substitutions with equivalent spheres and ellipsoids have a minimal impact compared to already smooth real particles. Tortuosity is doubled when the Poisson reconstruction coefficient (controlling the accuracy of the particle surface) is varied over the range of available values. This suggests that even small-scale surface features can drastically hinder ionic diffusion, emphasizing the need for smooth and spherical particle designs in battery manufacturing. Also, the comparison of the numerical results with experimental EIS measurements shows that a simple rescaling is necessary to account for the important discrepancy in tortuosity due to the insulating role of binder and inactive material in real electrodes.

The study also reveals the limitations of the Bruggeman model when applied to the real graphite particles of the database. Tortuosity shows a dependence on porosity closer to $\tau \propto \frac{1}{\phi}$ than to $\tau \propto \frac{1}{\sqrt{\phi}}$ (Bruggeman's prediction). This means that tortuosity might be underestimated in industrial applications, leading to overestimated performance in operating batteries, and this work presents a new quantitative relationship between tortuosity and pressure to help anticipate the diffusion properties. In particular, tortuosity is more sensitive to porosity than expected, highlighting the need to carefully control the pressure applied to the battery by the calendaring process, as well as the casing, degradation mechanisms, or other external factors.
A trade-off is critical for optimizing the battery performance: while high pressures are necessary to achieve high electrode density, they also risk significantly increasing tortuosity, which can degrade battery performance at high charge and discharge rates. Thus, fine-tuning the pressure is essential to balance these competing demands.

Finally, the workflow developed in this study, which integrates the construction of a single-particle database (using X-ray nanotomography, image processing, and meshing) and microstructural simulations (sedimentation, compression, and diffusion, which serve as digital twins of the manufacturing, calendaring, and EIS measurements), provides a robust framework for analyzing and understanding the microstructural evolution of electrodes. Extracting the mesh of individual particles enables the generation and simulation of a wide range of microstructures with complete control over the particle shape and size distribution. Non-exhaustive possibilities of this workflow include: simulating a microstructure of a unique duplicated particle, removing particles based on geometrical criteria, or replacing every particle with a slightly deformed analog, to create and simulate ad-hoc microstructures.

In summary, this work advances our understanding of the relationship between compression, particle morphology, and tortuosity in graphite anodes. The insights gained here can inform the development of advanced manufacturing techniques aimed at producing high-performance lithium-ion batteries with optimized ionic transport properties. Future studies could explore the integration of these findings into industrial processes, as well as the extension of this methodology to other battery materials, such as silicon-based anodes or cathode materials.

\clearpage

\section*{Appendix}

\subsection*{Softwares}

The numerical FEM study carried out in this work is based on a database of individual graphite particles, that are meshed using the software Salomé \cite{SALOME} developped by the CEA (French Atomic Energy Commission) and EDF (French Electricity Company). These particles are then inserted in a workflow for the modeling of the sedimentation, compression and ionic diffusion of multi-particle microstructures, which is achieved by the software Abaqus.

\subsection*{Numerical workflow: technical aspects}

\paragraph{Meshing:}

In Salomé, to get the volume mesh of the graphite particles shown in fig. \ref{poisson_reconstruction}, we use the VTK port of the Poisson Surface Reconstruction algorithm \cite{kazhdan2006poisson} from \cite{LorensenVtkPoisson}, as a ParaView filter. Poisson Surface Reconstruction is a popular algorithm in computer graphics and 3D meshing that allows to generate a closed surface mesh (i.e. a watertight mesh) from a point cloud and normals associated to the points. The idea of the algorithm is to create an indicator function with 1 inside the domain and 0 outside. Hence, the surface is an isosurface from the indicator function. It is computed in the 3D space with an improved version of the marching cubes algorithm. In our case, to compute the normals on the points, we call the Generate Surface Normals filter of ParaView. Then, we call the Poisson reconstruction filter with different Depth levels (coefficient called $\mathrm{PRC}$ in this article) to catch the wanted details. As the resulting mesh has too many triangles (due to the intersecting grid used in the marching cube algorithm), we call MeshGems-CADSurf (from 3DS Spatial) to generate a smoother and coarser mesh. Finally, we call MeshGems-Tetra to compute the volume mesh.

\begin{figure}[ht!]
    \centering
        \subfloat[Initial particle from tomography.]{\begin{adjustbox}{clip,trim=0.cm 0.cm 0.cm 0cm,max width=0.22\linewidth}
        \includegraphics{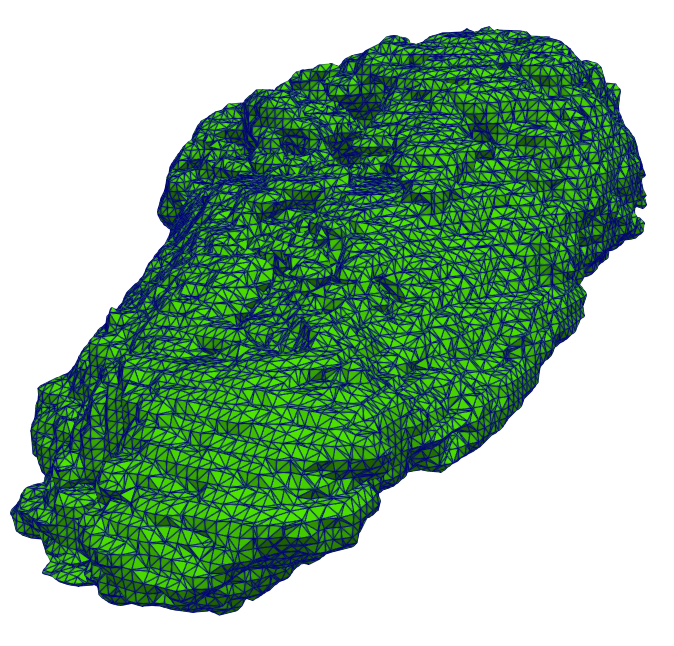}
\end{adjustbox}\label{initial_mesh}}\quad
         \subfloat[Surface normals computed by Generate Surface Normals filter (only a subsample of the glyphs is displayed).]{\begin{adjustbox}{clip,trim=0.cm 0.cm 0.cm 0cm,max width=0.22\linewidth}
         \includegraphics{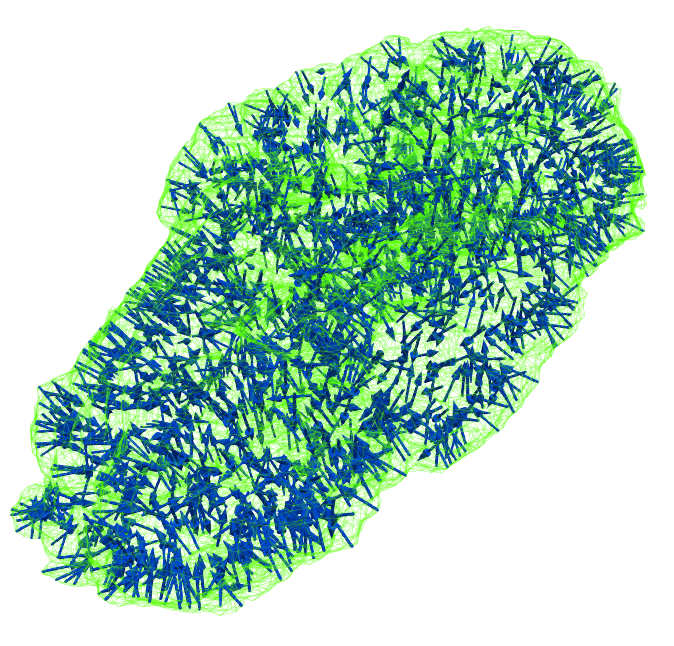}
\end{adjustbox}\label{surface_normal_glyphs}}\quad
         \subfloat[Resulting mesh from Poisson surface reconstruction with a depth of $\mathrm{PRC}=5$.]{\begin{adjustbox}{clip,trim=0.cm 0.cm 0.cm 0cm,max width=0.22\linewidth}\includegraphics{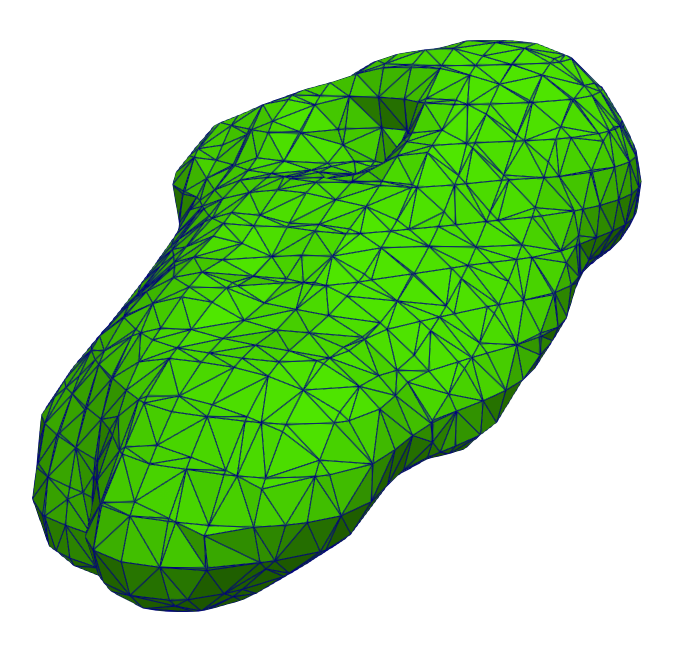}
\end{adjustbox}\label{poisson_resulting_mesh}}\quad
         \subfloat[Resulting mesh from MG-CADSurf remeshing.]{\begin{adjustbox}{clip,trim=0.cm 0.cm 0cm 0cm,max width=0.22\linewidth}
         \includegraphics{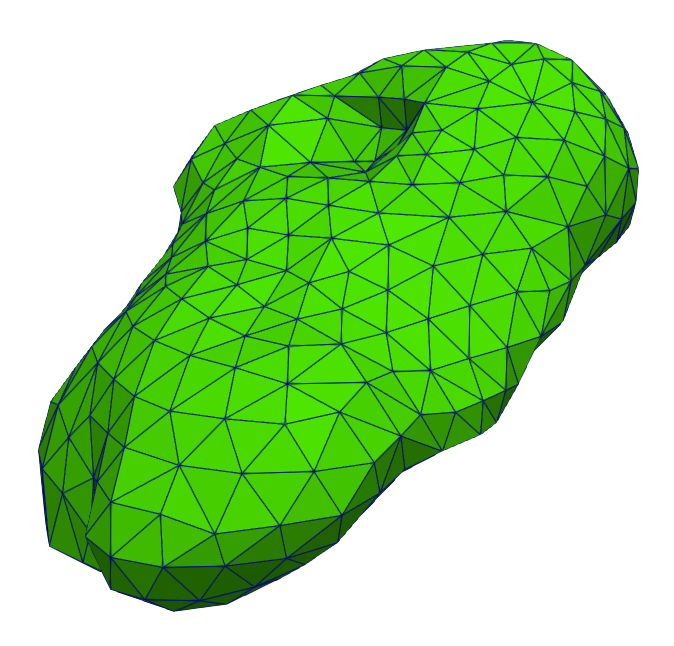}
\end{adjustbox}\label{mg_cadsurf_resulting_mesh}}
\caption{Different meshes got in the remeshing workflow for a specific particle.}
\label{remeshing_workflow}
\end{figure}

\paragraph{Sedimentation:}
 Randomly distributing particles in the volume means that if the number of particles required by the user is lower than the number of particles at our disposal (which is finite, around a hundred), then all the instanciated particles are different and chosen with uniform probability. In the opposite case, the instanciated particles are picked randomly, one after the other, in the set of particles at our disposal, with uniform probability. One particle can therefore be instanciated several times in this latter case. Once the particles are distributed in the volume, a gravity load is applied to make them fall onto the current collector.

 A fine tuning of these parameters may be required to get an enducted electrode in a minimum simulation time. Also, for very large assemblies, a strategy of progressive sedimentation (sedimentating several subsets of particles one after the other) has proven to enhance numerical efficiency and stability. The parameters required for simulating the sedimentation step are listed in table \ref{table:sedimentation}.
 
 \begin{table}[ht!]
\centering
\begin{tabular}{c c c c} 
 \hline
 Parameter &  Value & Unit \\ [0.5ex] 
 \hline
 Solver & Abaqus Explicit & -\\
 Element & C3D4 & -\\
 Young Modulus  & 200 &  GPa\\
 Density  & 1 & g.cm$^{-3}$\\
 Material damping & 0.1 & ns$^{-1}$\\
 Simulation time & 20000 & ns\\
 Gravity load (constant) & 0.1 & µm.ns$^{-2}$ \\
 Friction coefficient & 0.9 & - \\
  [1ex] 
 \hline
\end{tabular}
\caption{\textbf{Model parameters} for the sedimentation. Some parameters differ from the usual values for graphite to accelerate the sedimentation simulation.}
\label{table:sedimentation}
\end{table}
 
\paragraph{Compression:}
To ensure the simulation remains quasi-static, the pressure is applied over a time of $20~\text{µs}$. Defining $\dot{\epsilon}$ the strain rate, $m$ the typical mass of a particle, $R$ the typical radius of a particle, and $P$ the pressure, this corresponds to an inertia number of $I := \dot{\epsilon}\sqrt{\frac{m}{2RP}}\simeq 10^{-3}$, which is far inferior than the upper bound of $10^{-2}$ required in \cite{da2005rheophysics} \cite{agnolin2007internal} for ensuring quasistaticity. This slow compression has the side-effect of increasing the simulation time. To keep this time reasonable (smaller than 48 hours), adaptive mass scaling was used. It has the effect of increasing the time increment of the explicit solver, which is controlled by the smallest element length divided by the material wave speed $\sqrt{\frac{E}{\rho}}$, with $E$ the Young modulus and $\rho$ the material density. Increasing $\rho$ for the smallest elements decreases the wave speed which increases the time increment. We checked that the amount of added mass is very small (less than $1\%$ of the total mass in practice), which is the consequence of only a few elements being substantially smaller than the typical element length.  To reduce the numerical cost, linear C3D4 elements are used. A low mesh refinement may therefore result in a stiffer system, which explains why the value of the porosity is not exactly the same at the end of the compression simulation, depending on the mesh refinement. The parameters required for simulating the compression step are listed in table \ref{table:compression}.


 \begin{table}[ht!]
\centering
\begin{tabular}{c c c c} 
 \hline
 Parameter &  Value & Unit \\ [0.5ex] 
 \hline
  Solver & Abaqus Explicit & -\\
 Element & C3D4 & -\\
 Young Modulus  & 15 &  GPa\\
 Poisson ratio & 0.25 & -\\
 Density  & 2.2 & g.cm$^{-3}$\\
 Simulation time & 20000 & ns\\
 Variable mass scaling in. time & 0.03 & ns\\
 Variable mass scaling frequency & 10 & increments\\ 
 Friction coefficient & 0.3 & - \\
 Maximal loading force & 3072 & mN \\
  [1ex] 
 \hline
\end{tabular}
\caption{\textbf{Model parameters} for the compression. The variable mass scaling frequency is kept in its Abaqus unit, which is not a frequency, but a number of increments. }
\label{table:compression}
\end{table}

\paragraph{Diffusion:}

The porous part is the result of the extrusion of a plain parallelepiped by the graphite particles. On two opposite sides of this porous part, a high electric potential $c_\mathrm{top}$ and a low electric potential $c_{\mathrm{bot}}$ are then imposed before solving for the flux $J$ in the sample. Two configurations are investigated to identify the impact of compression on tortuosity: in the "transverse" configuration the two chosen sides align with the compression direction, while the orthogonal direction is called "in-plane". The tortuosity is then deduced from the diffusion properties of the sample, as shown in the next paragraph.

Because of the extrusion, the porous part presents irregular voids inside its structure. The effective diffusion coefficient $D^{\mathrm{eff}} = D \frac{\phi}{\tau}$, where $\phi$ is the porosity and $\tau$ is the tortuosity, takes into account the impact of this extrusion on the previous diffusion coefficient of the plain parallelepiped, noted $D$. In this formula, high porosity corresponds to a small removal of matter by the extrusion and therefore to a good conservation of the diffusivity of the material. Similarly, a low tortuosity indicates that the graphite particles mostly align with the flux and have a moderate impact on the diffusion properties of the bulk material.
The effective diffusion coefficient is computed from the relation
    $J = -D^{\mathrm{eff}} \nabla c$,
where $c$ is the potential, verifying the Poisson equation $\Delta c = 0$ in the sample. The quantity $\nabla c$ can then be estimated on both sides of the sample of length $L$, leading to
    $D^\mathrm{eff} = - \frac{LJ}{c_\mathrm{top} - c_\mathrm{bot}}$, which finally gives eq. \ref{tortuosite}.
The values of the bulk diffusion coefficient $D$ and of the potential difference $c_\mathrm{top} - c_\mathrm{bot}$ are not relevant here (and kept equal to one), because of the linearity of the Poisson equation, meaning that an increase of these quantities leads to an increase of $J$ in the same proportions, which has no final impact on $\tau$.

 Because of the cropping of the sample after the compression phase, the boundaries where the potential is applied might present holes. To ensure that every sample has the same potential-imposed surface, an extra volume (without holes) of a small depth ($1/50$ of the total depth) is added to these boundaries.

 The numerical resolution of the diffusion equation is based on a Eulerian mesh, which has one advantage: it is easy to implement and is very robust. However the size of the cell is a parameter that should be chosen carefully. If too large, the mesh would not be able to capture the small spaces between the particles and would yield an irregular surface on scales of the same order of magnitude than the characteristic length of the particles irregularities. If too small, the computational cost and memory usage becomes prohibitive. 

 \begin{figure}[ht!]
    \centering
         \subfloat{\begin{adjustbox}{clip,trim=0.cm 7.cm 0.cm 0cm,max width=1\linewidth}\includegraphics{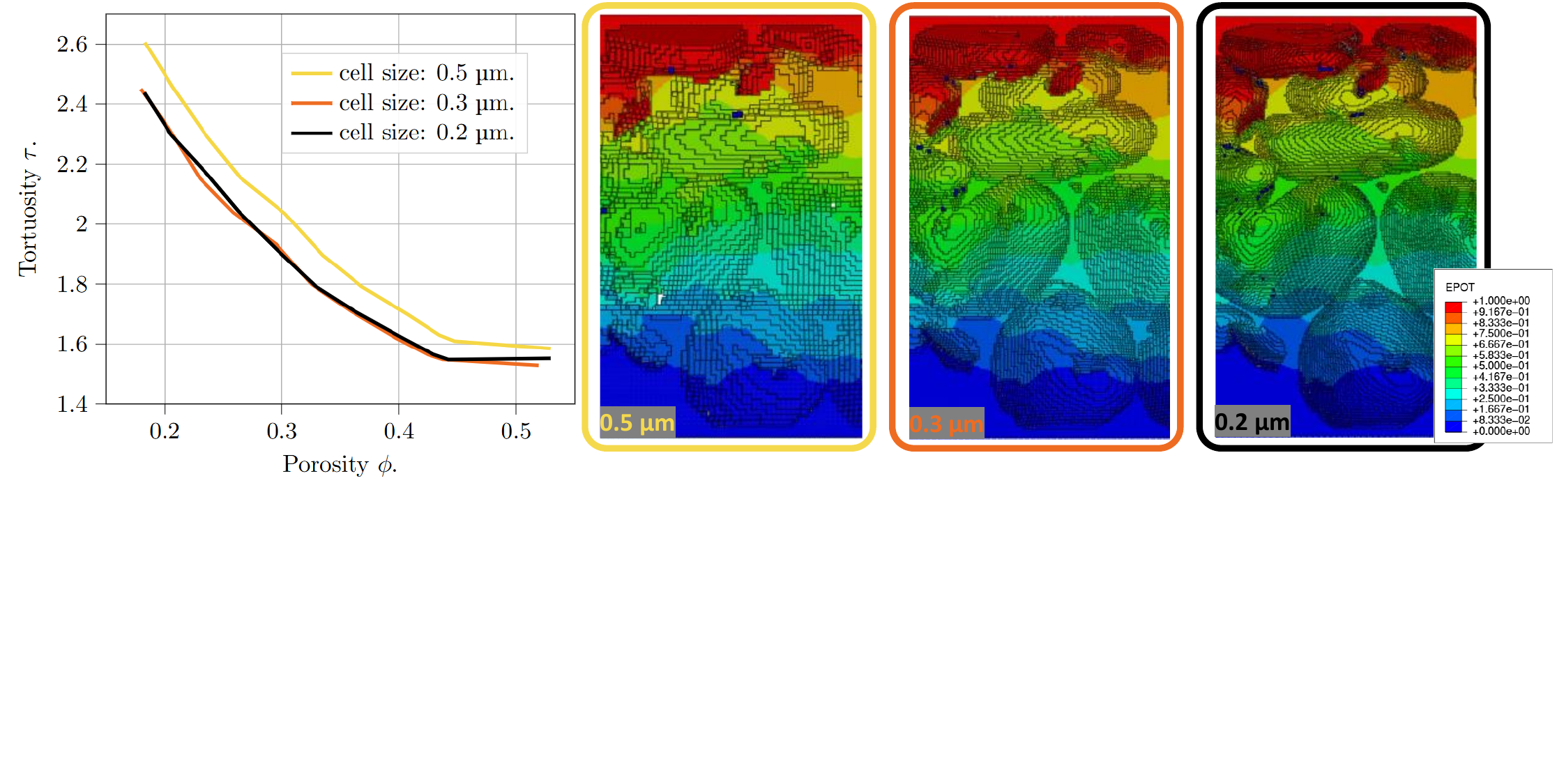}
\end{adjustbox}}
\label{voxel_size}
\caption{\textbf{Effect of the Eulerian cell size on the accuracy of tortuosity computation.} The left panel shows for different values of the cell size the curve of tortuosity plotted in function of porosity. The right panels show the electric potential in a color scale, in cross-sections of the sample, for the same cell size parameters than on the left panel. In particular, an important variation of the surface smoothness can be observed on these cross-sections. }
\end{figure}


To this end, a small sample of real graphite particles, with intermediate Poisson reconstruction coefficient (equal to $4$ in the software) was studied with variable cell sizes. The tortuosity was measured in the transverse direction and results are summarised in fig. \ref{voxel_size}. They show that as the cell size diminishes, the values of tortuosity converge and become rapidly independent of this parameter. The cross sections show that small cell sizes ($0.3~\text{µm}$ or $0.2~\text{µm}$) preserve well the shape of particle surfaces and the small gaps between particles. A cell size of $0.5~\text{µm}$ is clearly too large for achieving correct results. On the other hand, a cell size of $0.2~\text{µm}$ is too computationally expensive to be handled well. The cell size of $0.3~\text{µm}$ was therefore chosen as a reasonable trade-off. The parameters required for simulating the diffusion step are listed in table \ref{table:diffusion}.

 \begin{table}[ht!]
\centering
\begin{tabular}{c c c c} 
 \hline
 Parameter &  Value & Unit \\ [0.5ex] 
 \hline
   Solver & Abaqus Standard & -\\
 Element & DC3D8E & -\\
 Eulerian cell size & 0.3 & µm\\
Electrical Conductivity & 1 & S.m$^{-1}$ \\
High electric potential &  1 & V\\
Low electric potential & 0 & V\\
  [1ex] 
 \hline
\end{tabular}
\caption{\textbf{Model parameters} for the diffusion. }
\label{table:diffusion}
\end{table}

\subsection*{Experimental setup for tortuosity measurements}

Symmetric pouch cells are manufactured using the graphite electrode that has been imaged using X-ray nanotomography. The electrode properties are described in table \ref{table:electrodes}. The cells are assembled in a dry room with electrode pieces of size 32$\times$32 mm and a Celgard separator M2000 20 µm thick of size 35$\times$35 mm. A commercial electrolyte LPX (EC:EMC:DMC 1:1:1 wt, LiPF$_6$ 1M) with 2\% VC additive is used to fill the sample in glove box. The electrolyte amount is chosen to have approximately 200\% electrolyte excess compared to the porous volume of the cell. The electrolyte conductivity at 25°C has been measured by independent EIS protocols and is set to 1.1 S.m$^{-1}$. In parallel, two other samples composed of a single separator in a pouch bag  are prepared, and filled with the same electrolyte amount. Those additional samples are used to calibrate the mechanical test bench before the tortuosity measurements.

\begin{table}[ht!]
\centering
\begin{tabular}{c c c c} 
 \hline
 Parameter &  Value & Unit \\ [0.5ex] 
 \hline
   loading & 10.45 & mg.cm$^{-2}$\\
 thickness & 74 & $\mu$m\\
 formulation & 85/X/X & AM/PVDF/Carbon\\
porosity (dry) & 0.35 & - \\
  [1ex] 
 \hline
\end{tabular}
\caption{Graphite electrode properties. }
\label{table:electrodes}
\end{table}

\begin{figure}
    \centering
    \includegraphics[width=0.9\linewidth]{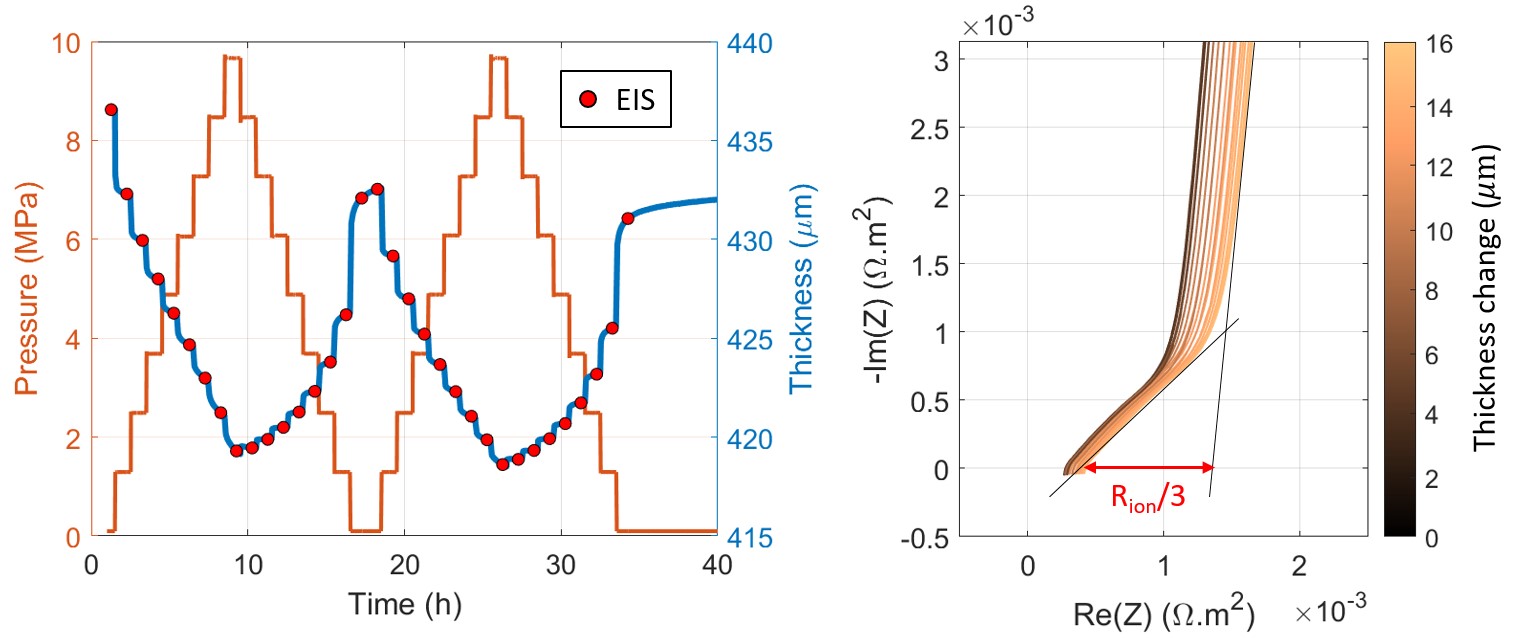}
    \caption{Illustration of the measurements obtained from the compression and EIS protocol. Two step-wise compression cycles up to 9.9 MPa are applied on the sample (orange curve, left panel). The sample thickness has a first rapid variation just after the pressure has changed, followed by a thickness relaxation over larger timescales (blue curve, left panel).  At the end of each compression step, EIS is applied from 100 kHz down to 2 Hz to measure the tortuosity. An illustration of the Nyquist diagrams is displayed on the right panel where the color refers to the sample thickness variation. The resistance $R_{ion}$ is deduced from the two linear fits at high and low frequencies as shown by the two black lines.   }
    \label{fig:protocol_EIS}
\end{figure}

The symmetric cells are then placed in a home-made mechanical test bench, and simultaneously connected to an electrochemical test bench BioLogic VMP. The mechanical test bench specifications are detailed in \cite{boivin2025increasing}. The mechanical protocol applied to the cell is composed of a first rapid compression cycle up to 10 MPa to match the interfaces between the sample and the bench, followed by two stepwise compression cycles from 0.1 to 10 MPa, in which EIS is applied to measure the tortuosity. More precisely, each pressure variation is followed by one hour at constant pressure to let the sample relax, and EIS is done just before switching to the next pressure value. A picture of the mechanical protocol is displayed in the left of fig. \ref{fig:protocol_EIS}.

EIS measurements are done in the range 100 kHz to 2Hz. The data perfectly correspond to the theory, with a Nyquist diagram starting at high frequency with a straight line at angle very close to 45°, followed at low frequency by a blocking signal with a slope close to 85°. The tortuosity is deduced from the measurements following the standard expression \cite{guy2025influence}
\begin{equation}
    \tau=\frac{R_{ion}\sigma\varepsilon}{2L} \label{tortuo expression}
\end{equation}
where $L$ is the electrode thickness without collector, $\sigma$ is the bulk electrolyte conductivity, $\varepsilon$ is the electrode porosity and $R_{ion}$ is the resistance obtained by intersecting the two high- and low- frequency fits with the real axis, as represented in the right of fig. \ref{fig:protocol_EIS}.

The porosity at different pressures is deduced from the thickness measured by the bench. Please note that the bench only gives the relative thickness variations, not the absolute value. At the end of the compression protocol, the sample is released from the bench and the absolute sample thickness is then immediately measured using a digital micrometer IP65 Mitutoyo within 1 $\mu$m accuracy. The thickness variations also include the separator, the pouch bag, and a contribution from internal bench deformation. To remove those additional contributions, the same compression protocol is applied to the two other samples composed of a single wet separator in a pouch bag. The electrode real thickness variation is deduced by the difference between the thickness measurements done with symmetric cells and with the single separator cell.

\label{section:appendix}

\end{document}